\documentclass[%
 reprint,
 amsmath,
 amssymb,
 aps,
]{revtex4-2}

\usepackage{graphicx}
\usepackage{dcolumn}
\usepackage{bm}
\usepackage{amsmath, amssymb}   
\usepackage{amsthm}             
\usepackage[colorlinks=true, linkcolor=blue, citecolor=blue, urlcolor=blue]{hyperref}
\usepackage{subcaption}
\usepackage{physics}
\usepackage{array}
\usepackage{booktabs}
\usepackage{xcolor}
\usepackage{tikz}
\usetikzlibrary{shapes.geometric}
\newcommand{\whitestar}{\tikz[baseline=-0.6ex]\node[star,star points=5,star point ratio=2.25,draw,fill=white,inner sep=1.3pt]{};}

\definecolor{mplblue}{HTML}{1F77B4}
\definecolor{mplorange}{HTML}{FF7F0E}
\definecolor{mplpurple}{HTML}{7B3FA0}

\theoremstyle{plain} 
\newtheorem{theorem}{Theorem}

\newtheorem*{definition*}{Definition}
\newtheorem{lemma}{Lemma}

\newcommand{\newterm}[1]{\textit{#1}}
\newcommand{\scalemethod}[1]{Method 1 - "Scale"}
\newcommand{\disruptmethod}[1]{Method 2 - "Disrupt"}

\renewcommand{\eqref}[1]{Eq.~(\ref{#1})}
\newcommand{\secref}[1]{Sec.~\ref{#1}}
\newcommand{\theoremref}[1]{Thm.~\ref{#1}}
\newcommand{\lemmaref}[1]{Lemma~\ref{#1}}

\newcommand{\condref}[1]{Condition~\ref{#1}}
\newcommand{\figref}[1]{Fig.~\ref{#1}}
\newcommand{\shorteqref}[1]{(\ref{#1})}

\newcommand{\sgt}{spectral graph theory}
\newcommand{\glh}{graph Laplacian Hamiltonian}
\newcommand{\slh}{skeleton Laplacian Hamiltonian}
\newcommand{\rop}{randomly augmented}

\usepackage{xcolor}
\usepackage[normalem]{ulem}

\begin{document}


\title{Scalable Generation of Spectrally Non-Trivial Graph Laplacian Hamiltonians with Polylogarithmic Pauli Decompositions}

\author{Ohad Lev}
\author{Noga Entin}
\author{Adi Makmal}
\email{adi.makmal@biu.ac.il}
\affiliation{
    Faculty of Engineering, Bar-Ilan University, Ramat Gan 5290002, Israel
}

\date{\today}

\begin{abstract}
    The Hermiticity of the adjacency and Laplacian matrices of undirected graphs provides a natural bridge between spectral graph theory and quantum computing, offering a compelling framework for analyzing and processing graphs via quantum algorithms. However, encoding these matrices as  Hamiltonians requires a Pauli decomposition that scales up to quadratically with the number of nodes, yielding an exponential complexity in terms of qubits, thus undermining potential quantum speedups. Moreover, constructing Hamiltonians from arbitrary Pauli strings rarely yields valid graph structures.
    To overcome these limitations, we present a proof-of-concept, scalable methodology to construct a class of $N$-node graphs using $\log_2N$ qubits, structured such that the Pauli decomposition remains  polynomial in the number of qubits. 
    We provide numerical evidence that our formulation generates graphs with non-trivial spectral properties: their spectra closely resemble those of density-matched Erd\H{o}s--R\'enyi graphs. This approach addresses a key bottleneck in graph-related quantum algorithms and is a step toward processing exponentially large graphs on quantum hardware.
\end{abstract}

\maketitle


\section{Introduction}
\label{sec:introduction}

Quantum computation~\cite{nielsen_chuang2010QC} holds the promise of solving certain problems more efficiently than classical computation~\cite{montanaro2016overview}, from simulating natural phenomena~\cite{feynman1982physics} to solving computational problems believed to be classically hard~\cite{bernstein_vaizrani1997quantum_complexity, shor1997factoring}. However, 
quantum hardware is inherently noisy \cite{dutta2025noise_survey},
rendering many quantum algorithms purely theoretical for the foreseeable future \cite{eisert2025mindgapsfraughtroad}, until technological advances allow the implementation of large-scale quantum error correction protocols \cite{roffe2019qec}.

In addition, designing novel and useful quantum algorithms is by no means an easy task \cite{shor2003more_quantum_algorithms}. Efficient quantum solutions for \textsf{NP}-complete problems are widely believed to be impossible, and are provably so in the black-box setting~\cite{bbbv1997strengths_qc, aaronson2005guest}. More broadly, the art of quantum algorithm design turned out to be much more subtle than one might have originally thought. Thus, the scientific front of quantum algorithms and applications research is crucial for the future of the field \cite{babbush2025grandchallengequantumapplications}, and for the potential of solving classically hard tasks with feasible resources. 

In this paper, we contribute to a relatively unexplored quantum algorithmic territory, at the domain intersection of quantum computing with 
\newterm{algebraic graph theory} \cite{godsil2001AGT} and \newterm{spectral graph theory} \cite{chung1997SGT}, whose central objects, graph matrices, are naturally Hermitian and can thus serve as Hamiltonian operators.

Beyond the standard representation of a graph by its nodes and edges, graphs can be encoded as matrices \cite{godsil2001AGT}, opening graph analysis to the tools of linear algebra and group theory; this is the domain of algebraic graph theory. Within it, spectral graph theory, on which we focus in this paper, studies graphs via the spectral analysis of their representing matrices, i.e., through their eigenvalues and eigenvectors \cite{chung1997SGT}.

A possibly surprising result of \sgt {} is that one can learn quite a lot about a graph's structure and properties by computing some eigenvalues and/or eigenvectors of the \newterm{adjacency matrix} or the \newterm{Laplacian matrix} of the graph \cite{chung1997SGT} (we define these matrices explicitly in \secref{subsec: graph_matrices}).
For example, the second-smallest eigenvalue of the Laplacian, $\lambda_2$, known as the \newterm{algebraic connectivity} \cite{fiedler1973algebraic_connectivity, deabreu2006algberaic_connectivity}, is a central concept in \sgt, reflecting the graph's connectivity and bounding many graph invariants \cite{mohar1991laplacian}, as detailed below. 

Most graph matrices are symmetric matrices over the field of real numbers. As mentioned above, this simple fact gives rise to their potential application in the field of quantum computation, since Hamiltonian operators, a central input to many quantum algorithms~\cite{riken2014quantum_simulation, guzik2005molecular, farhi2014qaoa}, are represented by Hermitian matrices, and every symmetric matrix over the real numbers is also Hermitian.

As envisioned already in the early days of quantum computation, simulating Hamiltonian dynamics is the most natural task for quantum computers \cite{feynman1982physics}. For certain classes of Hamiltonians, such as local or sparse Hamiltonians, this task can be performed efficiently by a universal quantum computer \cite{lloyd1996universal,berry2007sparse_hamiltonians}. As a consequence, it is expected that useful Hamiltonian simulations will be among the first real-world applications where quantum computers outperform classical computers \cite{childs2018simulation, yoshioka2024condensed_matter_crossover, marthaler2025good_use_case_quantum}, possibly without the need to implement full fault-tolerant schemes \cite{granet2025superconducting}.

A natural first step toward harnessing quantum computation for graph analysis is therefore to express graph matrices as Hamiltonians. 
We call such Hamiltonians \newterm{graph matrix Hamiltonians}. This has indeed been done in earlier works, primarily in, but not limited to, the context of quantum walks (see below). However, given an arbitrary Hermitian matrix, there is no guarantee that its implementation as a Hamiltonian operator, i.e., via its decomposition into Pauli strings (see \secref{subsec: pauli_basis_hamiltonians}), is efficient; in fact, the general case is exponentially costly in the number of qubits $q$.

\begin{figure}
    \centering
    \includegraphics[width=1\linewidth]{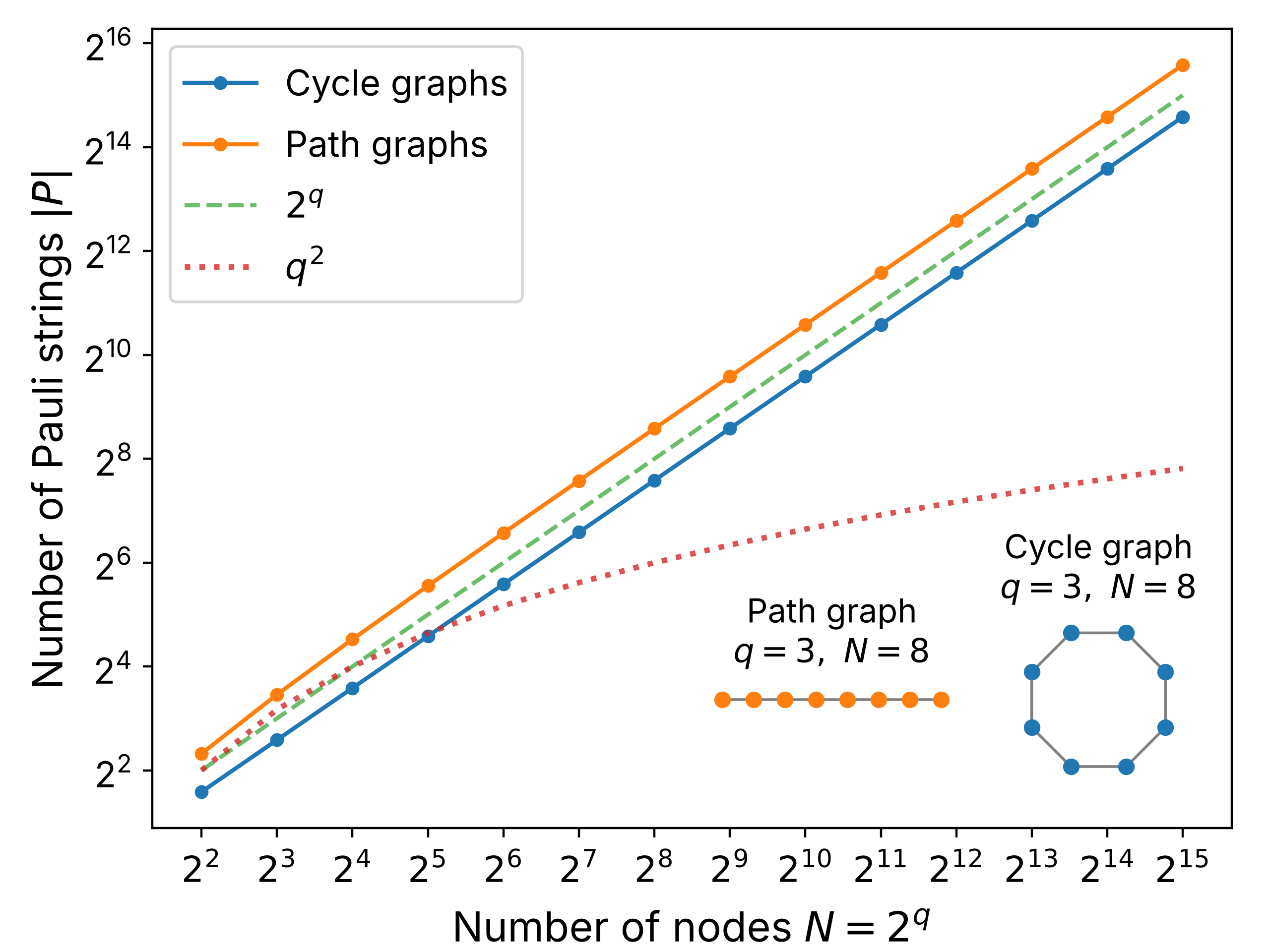}
    \caption{The number of Pauli strings $|P|$ in the decomposition of path and cycle graph Laplacians, two elementary graph families with well-understood properties. $|P|$ grows linearly with the number of nodes $N$ and hence  exponentially with the number of qubits $q$. The reference curves $2^q$ and $q^2$ are shown for comparison (log–log scale).  Illustrations of a path graph and a cycle graph  with $N = 8$ nodes are given as well.}
    \label{fig:pauli_decomposition_trivial_graphs}
\end{figure}

Moreover, even for simple, symmetric, sparse graph families, such as $N$-node cycle $(C_N)$ or path $(P_N)$ graphs, the number of terms in the Pauli decomposition of their associated matrices scales exponentially with the number of qubits $q$ (where $N=2^q$), see Fig.~\ref{fig:pauli_decomposition_trivial_graphs}. 
Note, by contrast, that generating exponentially large matrices with sparse Pauli representations is a trivial task: 
one can simply combine a few Pauli strings of length $q$ to form a $2^q \times 2^q$ matrix. The fundamental difficulty, however, is that such a construction almost never yields a matrix representing a valid graph.

Hence, in this paper, we focus our study on the following core question: \textbf{Can we formalize a framework that enables the generation of 
non-trivial graph families 
whose graph matrix Hamiltonians admit an efficient Pauli representation?}
We clarify that ``non-trivial'' refers, in principle, to graph families with properties that are not known to be efficiently computable classically; here, we consider the spectrum of the graph Laplacian. Likewise, ``efficient'' refers to the use of $q=\log_2(N)$ qubits and $\mathcal{O}(\mathrm{poly}(q)) = \mathcal{O}(\mathrm{polylog}(N))$ Pauli strings. We provide evidence that, for a certain class of graphs, the answer is positive. Specifically, we construct such a class of graphs, prove the efficiency of their Pauli representation, and numerically support their spectral non-triviality.

The potential benefit of formulating such a method is the capacity to analyze and utilize exponentially large graphs using tools from quantum computation. By further employing  techniques from \sgt, this approach may also pave a way to efficiently compute global properties of exponentially large and non-trivial graphs. 

The direction most extensively researched within the context of graph matrix Hamiltonians is the notion of the continuous-time quantum walk \cite{farhi1998quantum}.
This model serves as a quantum analogue of a classical random walk on graphs, where the adjacency or Laplacian matrix of a graph is used as a Hamiltonian operator. It was even shown that for a specific type of graphs, an exponential speedup is achievable via a quantum walk over any classical algorithm in a black-box (oracle) setup, i.e., where the complexity is measured in oracle queries \cite{childs2003exponential}. However, the quantum walk model assumes that efficient oracular retrieval of each node's neighbors is possible, and does not account for the complexity of Hamiltonian decomposition into the Pauli basis.

Beyond quantum walks,
there exist other interesting works built upon the notion of graph matrix Hamiltonians. Spectral clustering is a well-known application of \sgt, and as such, it received a quantum version \cite{kerenidis2021quantum_spectral_clustering}. A quantum algorithm has also been developed for graph sparsification 
\cite{de_wolf2022sparsification}, also an application of \sgt. These examples offer polynomial speedups but, similar to the quantum walk case, they rely on the assumption that the graph data can be efficiently accessed by the quantum algorithm. 

For completeness, we note that graph encodings have also been studied extensively within the context of variational quantum algorithms (VQAs)~\cite{cerezo_et_al2021vqas}.
These range from the one-to-one node-to-qubit $\mathcal{O}(N)$ encoding \cite{farhi2014qaoa}, to the more qubit-efficient node-to-amplitude $\mathcal{O}(\log N)$ encoding \cite{rancic2023maxcut, qemc2026} (where \cite{rancic2023maxcut} also leveraged the notion of graph matrix Hamiltonians), as well as intermediate qubit-economical regimes \cite{angelakis2021qubit_efficient, aolita2025optimization_few_qubits}.

In this paper, we are not restricted to any specific algorithm or computational problem; rather, we pursue a foundational, proof-of-concept goal: formalizing an efficient quantum Hamiltonian construction for some family of non-trivial, exponentially large graphs. 
We believe that by establishing such formalism, various quantum algorithms can be harnessed to compute graph properties or utilize the underlying graph structure in ways that would otherwise have been computationally out of reach.

The rest of the paper is structured as follows. First, in \secref{sec:theoretical_background}, we provide the necessary mathematical and theoretical foundations. Then, in \secref{sec:results} we describe our new formalism in a step-by-step, rigorous approach. In \secref{sec:numerical_analysis} we present numerical findings regarding our generated graph instances, mainly to support our conjecture about their spectral non-triviality. Lastly, a discussion on possible caveats and potential applications of the proposed method appears in \secref{sec:discussion}.


\section{Theoretical Background}
\label{sec:theoretical_background}

\subsection{Graph Matrices} \label{subsec: graph_matrices}
The most fundamental matrix that encodes a graph structure is the \newterm{adjacency matrix}. Consider a simple, \textit{undirected} graph $G = (V, E)$, consisting of a node set $V$ of $N = |V|$ nodes and an edge set $E$. We denote its adjacency matrix by $\mathbf{A}(G)$, defined as:

\begin{equation}
    \label{unweighted_adj_matrix}
    \mathbf{A}(G) = [a_{ij}]_{i,j = 1}^{N}, \quad
    a_{ij} = \begin{cases}
        w_{ij} \quad \text{if } \{i,j\} \in E \\
        0 \quad \text{otherwise},
    \end{cases}
\end{equation}
where $w_{ij} \in \mathbb{R}^+$ denotes the edge weight. For an unweighted graph, $w_{ij}=1 \ \forall \ \{i,j\} \in E$.
The \newterm{degree matrix} $\mathbf{D}(G)$ of a weighted graph   is a diagonal matrix that holds the weighted degrees of the graph's nodes over the diagonal:

\begin{align}
    \label{deg_matrix}
    \mathbf{D}(G) = \mathrm{diag} \big[ d_i \big], \quad
    i = 1, \dots, N
\end{align}
with $d_i = \mathrm{deg}(i)=\sum_{j}a_{ij}$.

A core concept in this paper is the \newterm{weighted Laplacian matrix} $\mathbf{L}(G)$, built from the adjacency and the degree matrices as follows:

\begin{align}
    \label{eq:laplacian_matrix}
    &\mathbf{L}(G) = \mathbf{D}(G) - \mathbf{A}(G). 
\end{align}

All these square matrices are symmetric and real, of dimensions $N \times N$; hence, they are also Hermitian. Consequently, they admit full eigen-decompositions with $N$ real (and thus sortable) eigenvalues and corresponding eigenvectors, although their spectra may be degenerate.

There exist several variants and generalizations of the Laplacian matrix, such as the normalized Laplacian, the signed Laplacian, and more \cite{chung1997SGT}. In this paper, we restrict our attention to the standard weighted combinatorial Laplacian of undirected graphs with positive edge weights as defined in \eqref{eq:laplacian_matrix}. This restriction guarantees that the Laplacian is positive semidefinite, preserving the standard spectral properties discussed below.

We now outline several useful properties of the Laplacian matrix. Some of these are essential as we make use of them in the next sections, while others are presented to highlight potential applications that can be built upon the formalism we present in this paper. These include:
\begin{enumerate}
    \item The (weighted) Laplacian matrix is positive semidefinite, implying that all its eigenvalues are nonnegative real numbers.
    \item The smallest eigenvalue of a (weighted) Laplacian is always $\lambda_1 = 0$ since, in addition to item 1, each row of $\mathbf L$ sums to zero, so that the all-ones vector $\mathbf 1$ satisfies $\mathbf L\mathbf 1=\mathbf 0$.
    \item The algebraic multiplicity of $\lambda_1$ equals the number of connected components in the graph; hence, the graph is connected if and only if the  Laplacian's second-smallest eigenvalue $\lambda_2$ 
    (the algebraic connectivity) 
    satisfies $\lambda_2>0$, with larger $\lambda_2$ indicating stronger connectivity \cite{fiedler1973algebraic_connectivity, deabreu2006algberaic_connectivity}.
    \item The graph cut induced by a graph partition vector $\mathbf{x}\in\{\pm1\}^{N}$  equals $\tfrac{1}{4}\mathbf{x}^\mathsf{T} \mathbf{L}(G) \mathbf{x}$, which underlies Laplacian-based formulations of the MaxCut problem as in \cite{rancic2023maxcut}. 
\end{enumerate}

\subsection{The Pauli Basis and Quantum Hamiltonians}
\label{subsec: pauli_basis_hamiltonians}

The matrix representation of a quantum Hamiltonian on $q$ qubits is of dimension $2^q \times 2^q$, and thus quickly becomes intractable. A widely used alternative is to expand the Hamiltonian in the Pauli basis, constructed from the identity and single-qubit Pauli operators:

\begin{equation}
\label{eq:pauli_matrices}
    \begin{aligned}
    \mathbf{I} &= \begin{bmatrix} 1 & 0 \\ 0 & 1 \end{bmatrix}
    &\quad
    \mathbf{Y} &= \begin{bmatrix} 0 & -i \\ i & 0 \end{bmatrix} \\
    \mathbf{X} &= \begin{bmatrix} 0 & 1 \\ 1 & 0 \end{bmatrix}
    &\quad
    \mathbf{Z} &= \begin{bmatrix} 1 & 0 \\ 0 & -1 \end{bmatrix}
    \end{aligned}
\end{equation}

A \newterm{Pauli string}  $\mathbf{P}\in \{\mathbf{I, X, Y, Z}\}^{\otimes q}$ is a tensor product of $q$ such operators, one per qubit. The $4^q$ Pauli strings form the \newterm{Pauli basis} for the space of $2^q \times 2^q$ matrices. Since a matrix is Hermitian if and only if its Pauli expansion coefficients are real, any Hamiltonian can be expressed as: 
\begin{equation}
    \label{hamiltonian_pauli_decomposition}
    \mathbf{H} = \sum_i \alpha_i \mathbf{P}_i, \quad \alpha_i \in \mathbb{R}.
\end{equation}
This representation is standard in  quantum computation,   
as hardware implementations typically require Hamiltonians in this decomposed form.


\section{Results: Constructing Scalable Graph Laplacian Hamiltonians}
\label{sec:results}

\subsection{Graph Laplacian Hamiltonians}
\label{subsec:graph_laplacian_hamiltonians}

We begin by stating the straightforward necessary and sufficient conditions for a Hermitian matrix to be a valid Laplacian matrix of a simple, undirected, and possibly weighted graph. 

\begin{lemma}[Characterization of Weighted Graph Laplacian Matrix]\label{lemma:hamiltonian_laplacian}
    A Hermitian matrix $\mathbf{H}$ is a valid
    Laplacian of an undirected graph with  positive edge weights if and only if:
    \begin{enumerate}
        \item $\mathbf{H}$ contains only real entries.\label{term_real_elements}
        \item The main diagonal entries of $\mathbf{H}$ are nonnegative.\label{term_positive_diagonal}
        \item The off-diagonal entries of $\mathbf{H}$ are nonpositive.\label{term_negative_off_diagonal}
        \item Every row and column of $\mathbf{H}$ sums to zero.\label{term_sum_zero}
    \end{enumerate}
\end{lemma}

\begin{proof}
($\Rightarrow$) 
Let $\mathbf{H}$ be the Laplacian of such a graph; by definition,
$\mathbf{H}=\mathbf{L}=\mathbf{D}-\mathbf{A}$
(\eqref{eq:laplacian_matrix}) with positive edge weights $a_{ij}=w_{ij}$,
and node degrees
$d_i=\sum_{j\neq i}a_{ij}$.
Hence $\mathbf{H}$ has real entries
(Condition~\ref{term_real_elements}),
nonnegative diagonal entries
$d_i\geq 0$
(Condition~\ref{term_positive_diagonal}),
and nonpositive off-diagonal entries
$-a_{ij}\leq 0$
(Condition~\ref{term_negative_off_diagonal}).
Moreover, since $a_{ii} = 0$ (no self loops), $H_{ii}=d_i=\sum_{j\neq i}a_{ij}$, so each row and column sums to zero
(Condition~\ref{term_sum_zero}).

($\Leftarrow$) Conversely, given
$\mathbf{H}$ satisfying
Conditions~\ref{term_real_elements}--\ref{term_sum_zero},
set graph weights to be
$w_{ij}=-H_{ij}$ for $i\neq j$ such that $H_{ij} \neq 0$.
These weights are positive by
Condition~\ref{term_negative_off_diagonal}.
Since $\mathbf{H}$ is real and Hermitian,
it is symmetric, so $w_{ij}=w_{ji}$.
Condition~\ref{term_sum_zero} gives
$H_{ii}=\sum_{j\neq i}w_{ij}$,
so $\mathbf{H}=\mathbf{D}-\mathbf{A}$
for the graph with these edge weights. 

Note that Condition~ \ref{term_positive_diagonal} is redundant, as it follows from Conditions \ref{term_negative_off_diagonal} and \ref{term_sum_zero}, but we state it for clarity.
\end{proof}

This characterization translates directly into Hamiltonian language:
\begin{definition*}[graph Laplacian Hamiltonian]\label{definition:graph Laplacian Hamiltonian}
We say that a Hamiltonian $\mathbf{\hat{H}}$ is a \newterm{graph Laplacian Hamiltonian} if its matrix representation in the computational basis is a (weighted) graph Laplacian matrix.
\end{definition*}


\subsection{Skeleton Laplacian Hamiltonians} \label{subsec:skeleton_laplacian_hamiltonians}

One type of a \glh \ that can be constructed from a linear combination of a small number of Pauli strings is the family of \newterm{skeleton Laplacian Hamiltonians}, which we now define.

Consider the subset of $q$-length Pauli string operators, consisting only of identity and $\mathbf{X}$ operators, excluding the all-identity string:

\begin{align}
    \label{eq:ix_q_set}
    IX_q = \{ \mathbf{I}, \mathbf{X} \}^{\otimes q} \ \backslash \ \mathbf{I}^{\otimes q}.
\end{align}
For example, when $q = 3$:
\begin{align}
    IX_3 = \{
        \mathbf{IIX, IXI, IXX, XII, XIX, XXI, XXX}
    \}.
\end{align}
We refer to the elements of $IX_q$ as \newterm{$IX_q$-matrices}, \newterm{$IX_q$-operators} or \newterm{$IX_q$-strings}, interchangeably. 

Let any combination of $d$ unique $IX_q$-strings form a subset $S_k \subseteq IX_q$. We denote the set of all such possible combinations as $\mathcal{S}_d = \{S_k\}_{k = 1}^{|\mathcal{S}_d|}$, where the number of possible combinations is:

\begin{equation}
    |\mathcal{S}_d| = {|IX_q| \choose d} = {2^q - 1 \choose d}.
\end{equation}

Finally, for given  
$q$, $d$ and a specific set $S_k$, the following construction yields a unique skeleton Laplacian Hamiltonian of a graph we call a \newterm{skeleton graph}, a $d$-regular, unweighted, not necessarily connected graph on $2^q$ nodes:
\begin{equation}
    \label{eq:skeleton_laplacian_construction}
    \mathbf{L}_{\text{skeleton}} (q, d, S_k) = d \mathbf{I}^{\otimes q} - \sum_{\mathbf{P} \in S_k} \mathbf{P}.
\end{equation}
By construction, $\mathbf{L}_{\text{skeleton}}$ is composed of $d+1$ Pauli strings, so its representation is efficient whenever the degree $d$ grows at most polynomially in $q$.

\begin{figure*}[t]
    \centering
    \resizebox{\textwidth}{!}{%
        \begin{tabular}{ *{6}{c !{\hspace{7pt}\vrule width 1.2pt\hspace{7pt}}} c }
            
            $\mathbf{L}_0 = \mathbf{II} - \mathbf{IX}$ &
            $\mathbf{L}_1 = \mathbf{II} - \mathbf{XI}$ &
            $\mathbf{L}_2 = \mathbf{II} - \mathbf{XX}$ &
            $\mathbf{L}_3 = 2\mathbf{II} - \mathbf{IX} - \mathbf{XI}$ &
            $\mathbf{L}_4 = 2\mathbf{II} - \mathbf{IX} - \mathbf{XX}$ &
            $\mathbf{L}_5 = 2\mathbf{II} - \mathbf{XI} - \mathbf{XX}$ &
            $\mathbf{L}_6 = 3\mathbf{II} - \mathbf{IX} - \mathbf{XI} - \mathbf{XX}$ \\[15pt]
            
            $\begin{bmatrix} 1 & -1 & 0 & 0 \\ -1 & 1 & 0 & 0 \\ 0 & 0 & 1 & -1 \\ 0 & 0 & -1 & 1 \end{bmatrix}$ &
            $\begin{bmatrix} 1 & 0 & -1 & 0 \\ 0 & 1 & 0 & -1 \\ -1 & 0 & 1 & 0 \\ 0 & -1 & 0 & 1 \end{bmatrix}$ &
            $\begin{bmatrix} 1 & 0 & 0 & -1 \\ 0 & 1 & -1 & 0 \\ 0 & -1 & 1 & 0 \\ -1 & 0 & 0 & 1 \end{bmatrix}$ &
            $\begin{bmatrix} 2 & -1 & -1 & 0 \\ -1 & 2 & 0 & -1 \\ -1 & 0 & 2 & -1 \\ 0 & -1 & -1 & 2 \end{bmatrix}$ &
            $\begin{bmatrix} 2 & -1 & 0 & -1 \\ -1 & 2 & -1 & 0 \\ 0 & -1 & 2 & -1 \\ -1 & 0 & -1 & 2 \end{bmatrix}$ &
            $\begin{bmatrix} 2 & 0 & -1 & -1 \\ 0 & 2 & -1 & -1 \\ -1 & -1 & 2 & 0 \\ -1 & -1 & 0 & 2 \end{bmatrix}$ &
            $\begin{bmatrix} 3 & -1 & -1 & -1 \\ -1 & 3 & -1 & -1 \\ -1 & -1 & 3 & -1 \\ -1 & -1 & -1 & 3 \end{bmatrix}$ \\[30pt] 

            \includegraphics[width=0.15\textwidth]{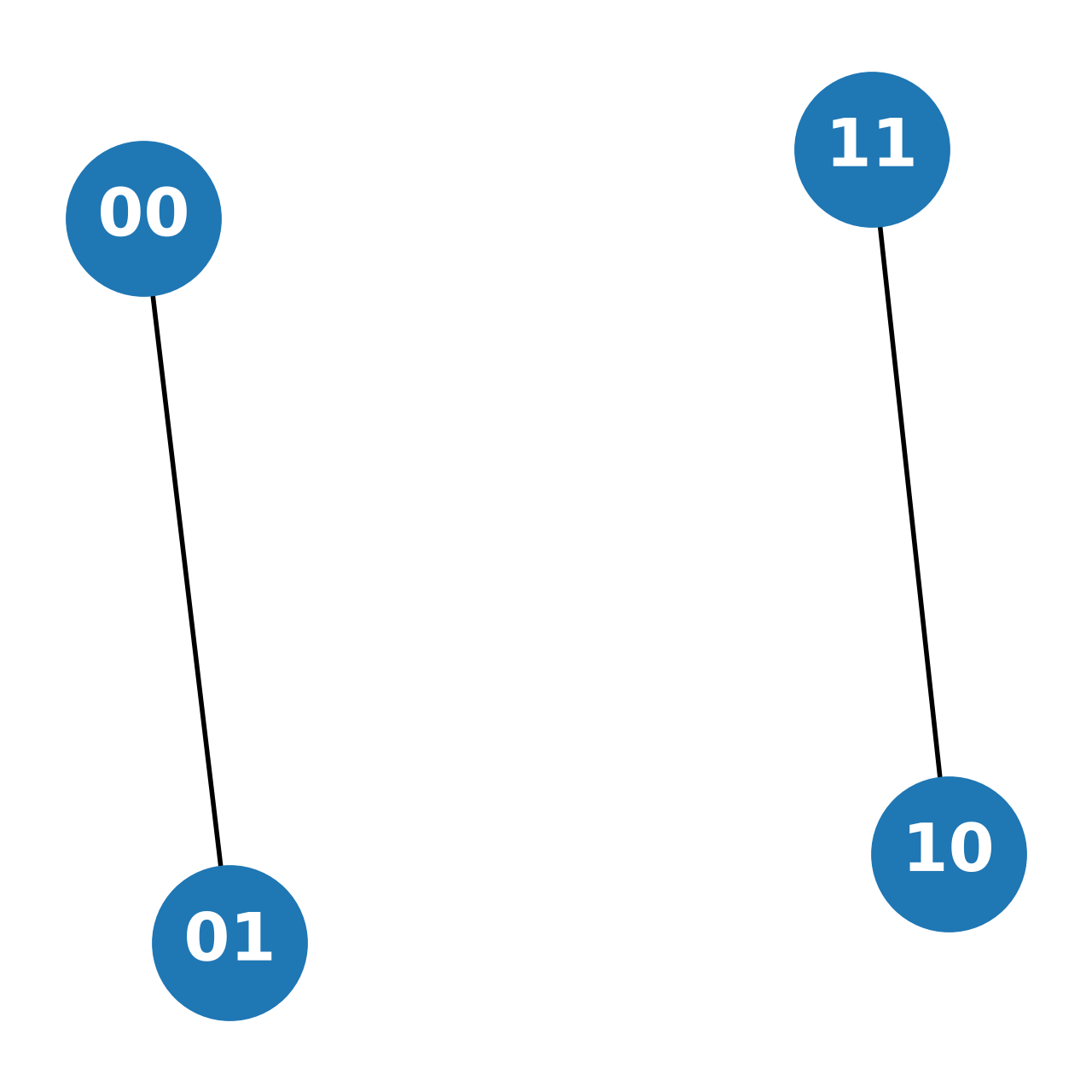} &
            \includegraphics[width=0.15\textwidth]{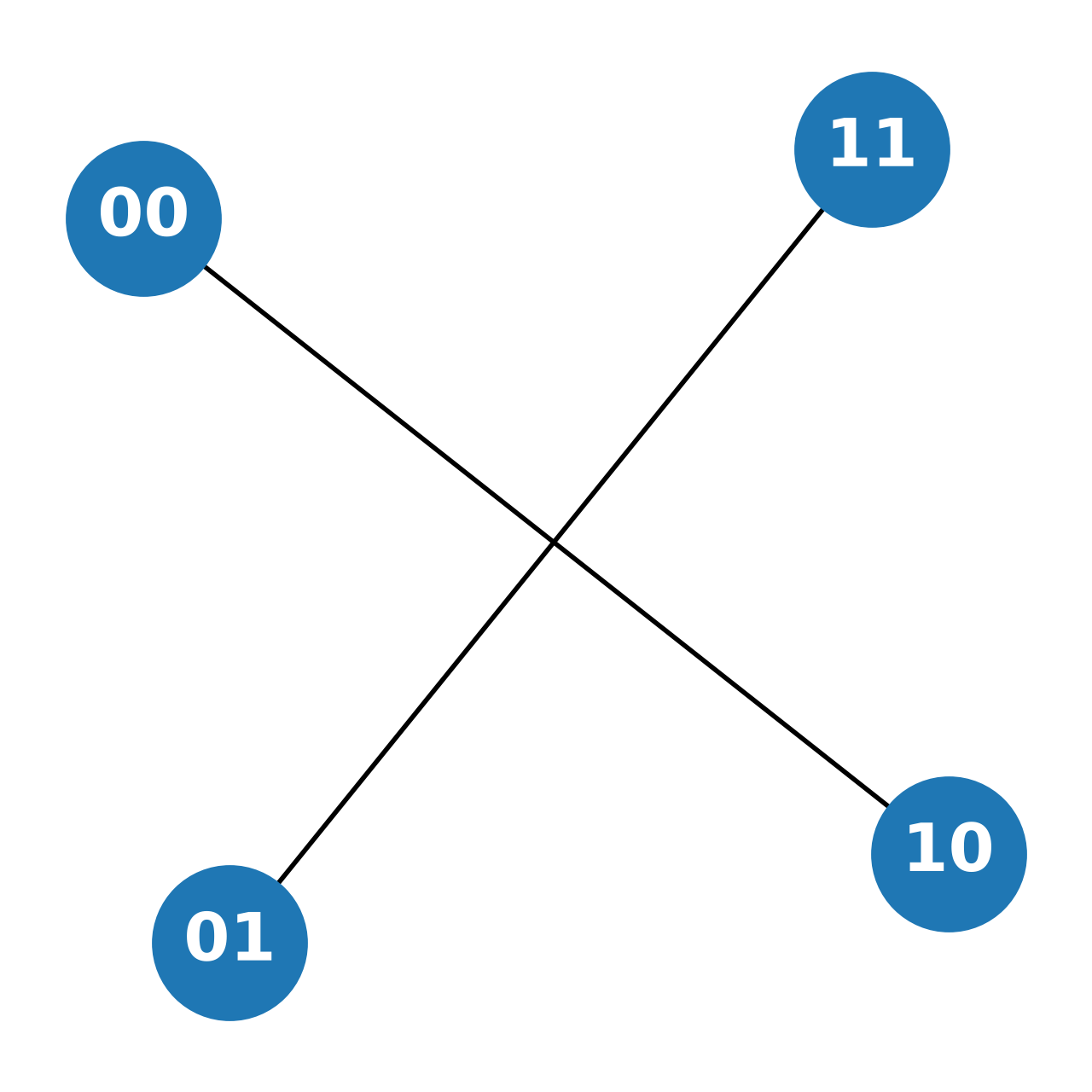} &
            \includegraphics[width=0.15\textwidth]{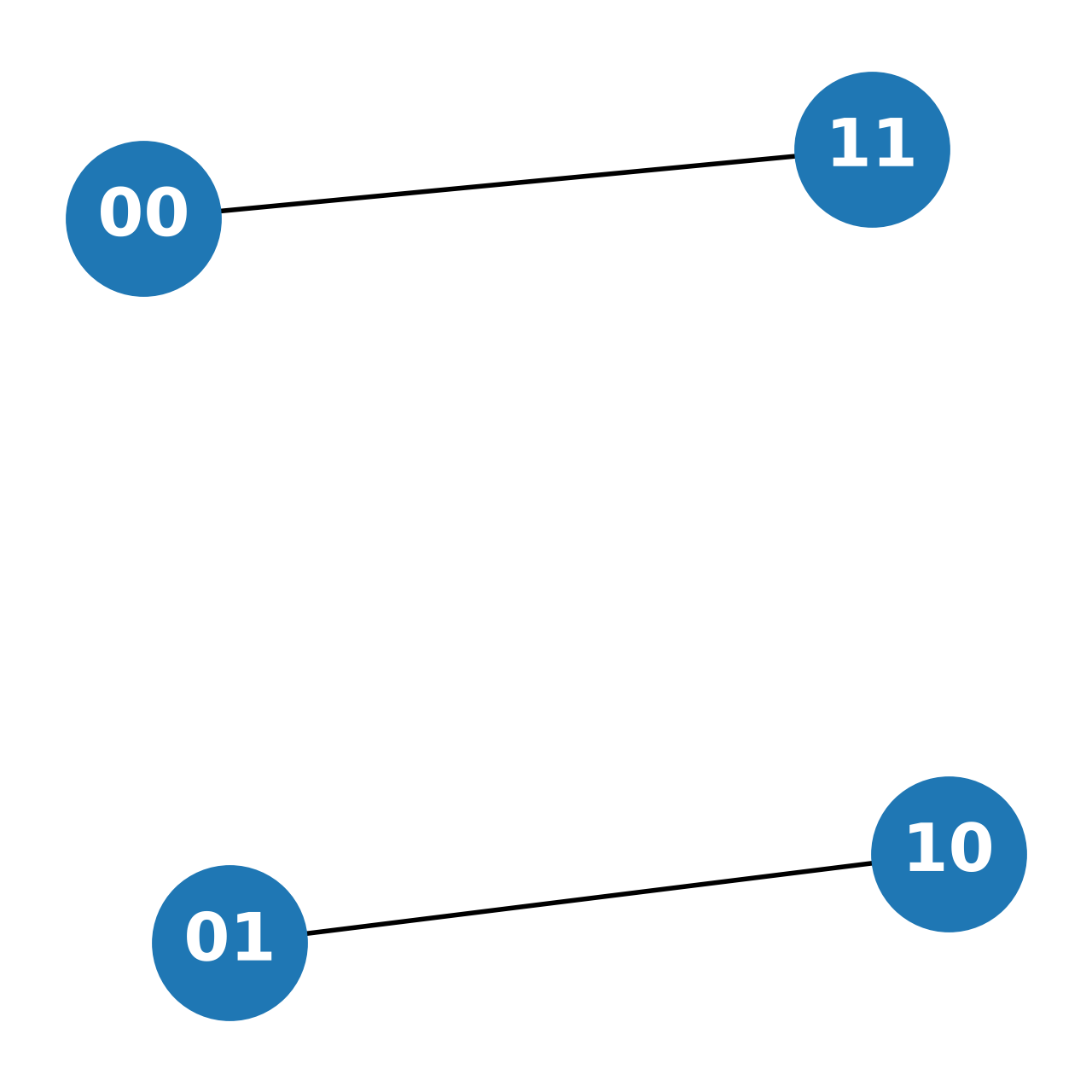} &
            \includegraphics[width=0.15\textwidth]{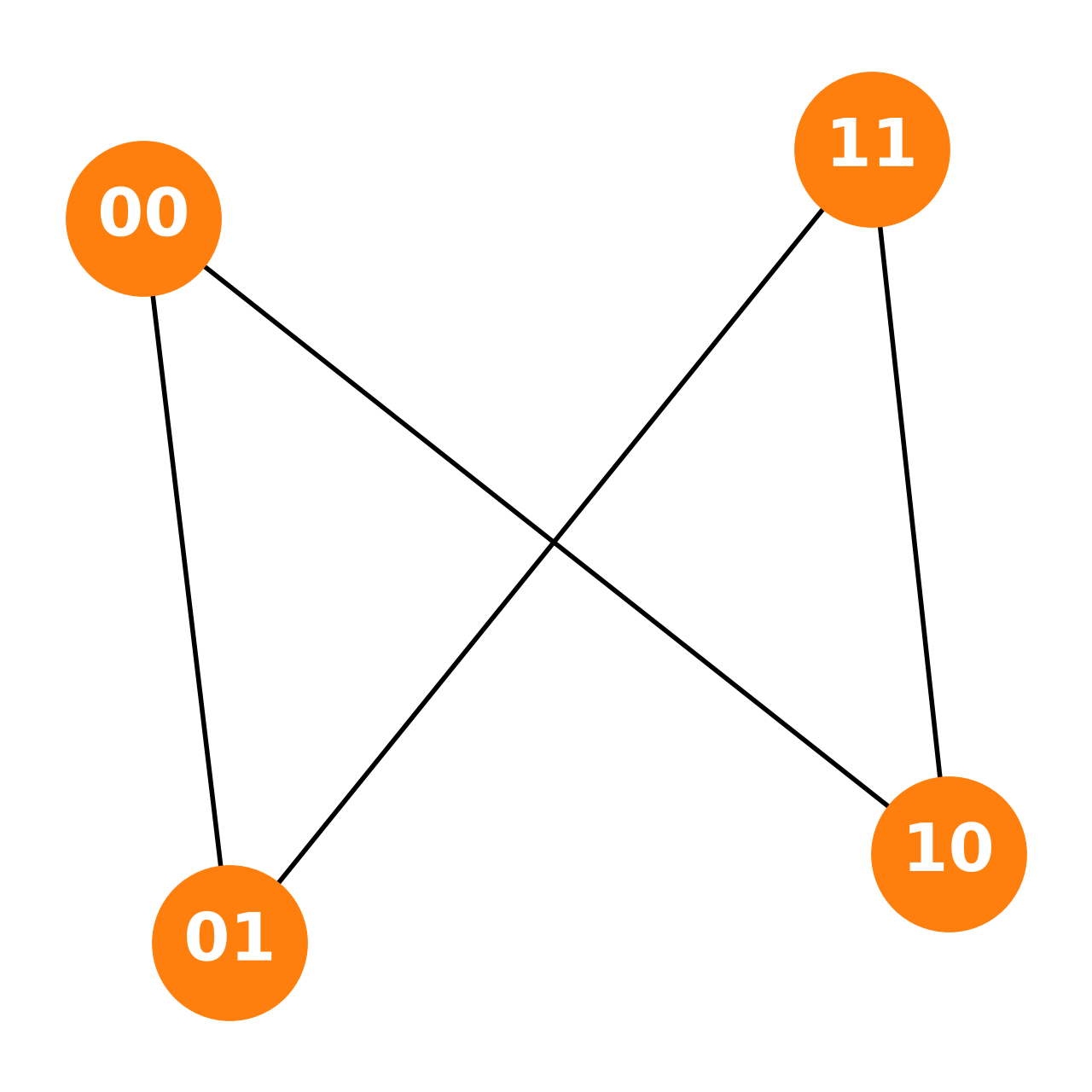} &
            \includegraphics[width=0.15\textwidth]{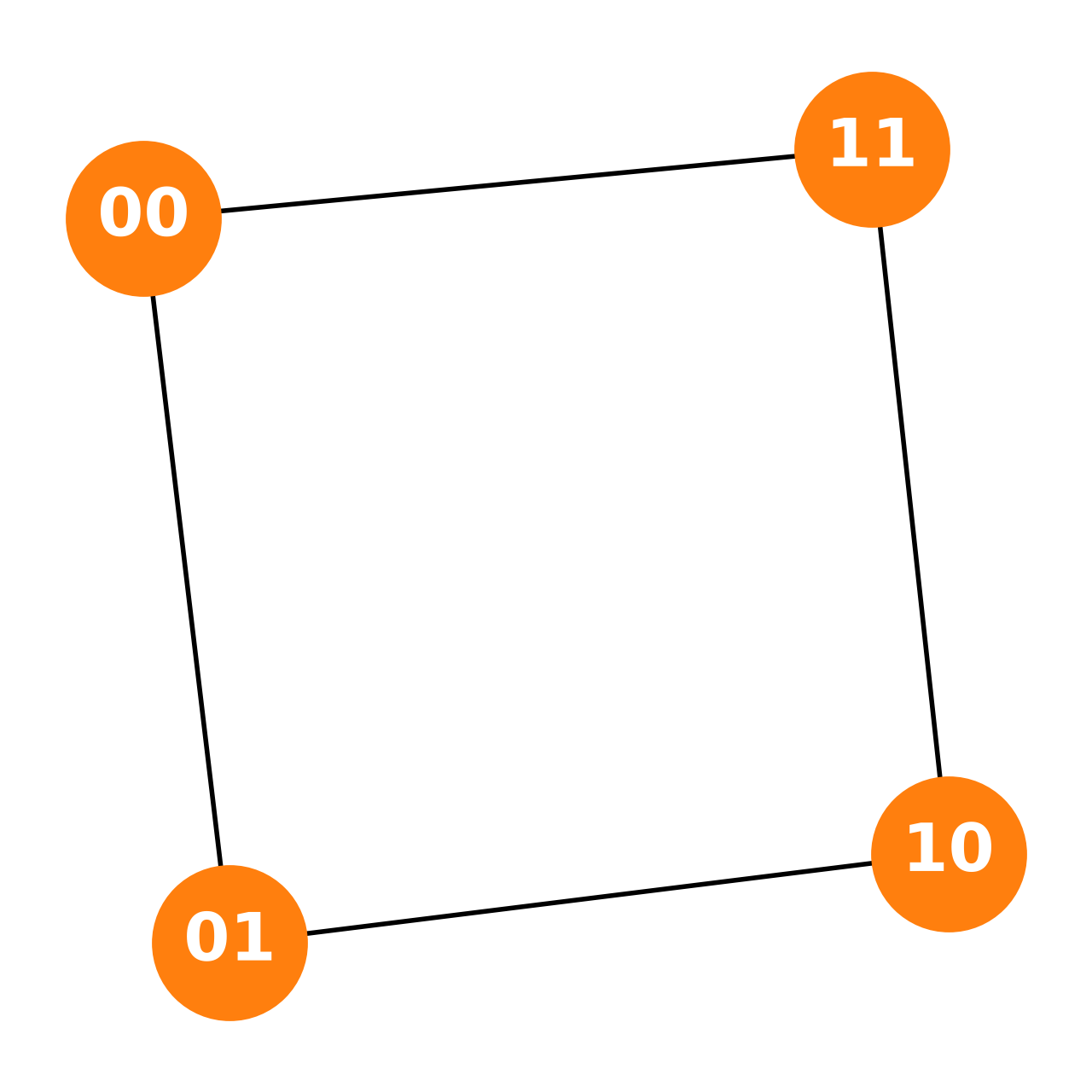} &
            \includegraphics[width=0.15\textwidth]{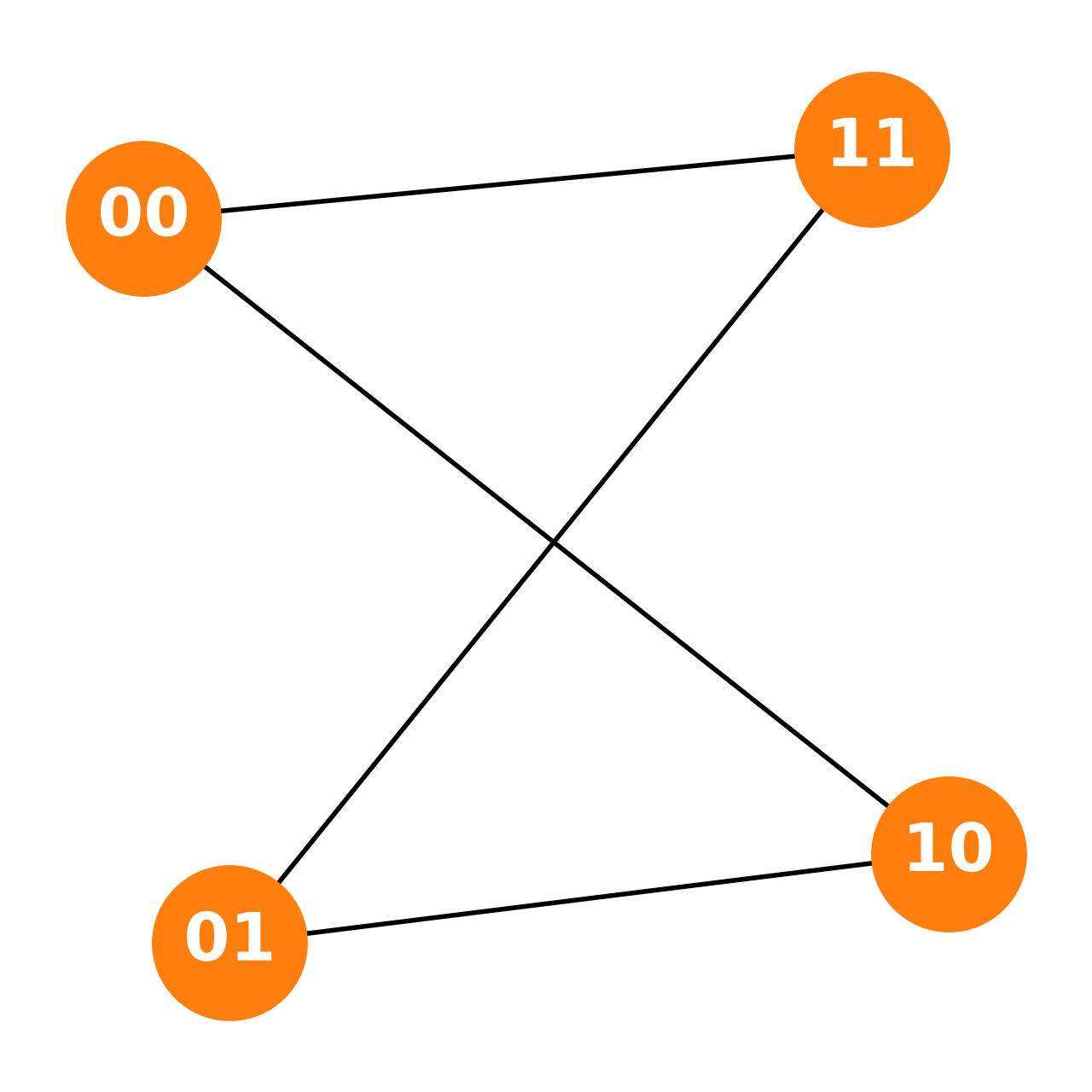} &
            \includegraphics[width=0.15\textwidth]{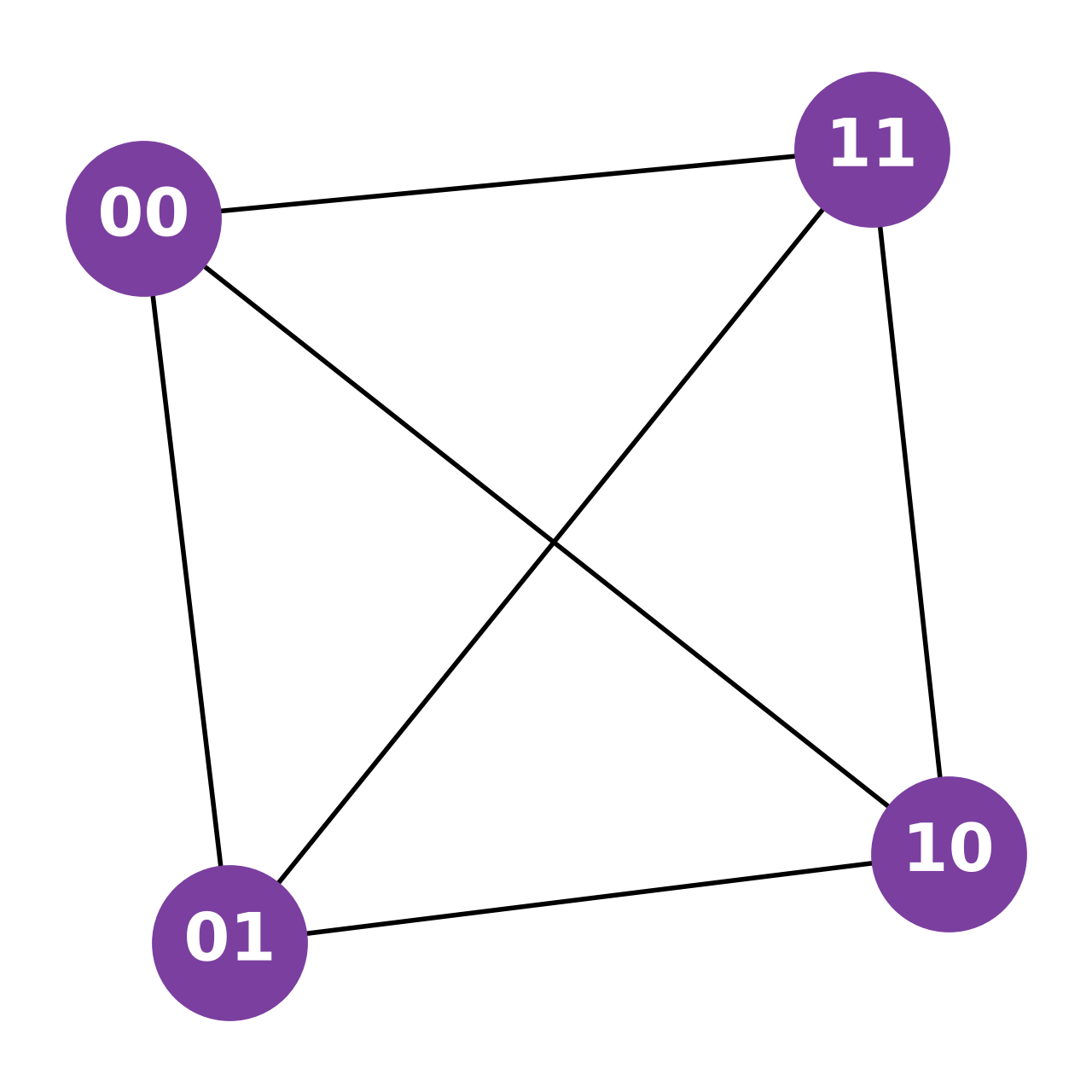} \\[10pt]

            \multicolumn{3}{c!{\hspace{7pt}\vrule width 1.2pt\hspace{7pt}}}{\hrulefill\ \textcolor{mplblue}{\large{$d=1$}}\ \hrulefill} &
\multicolumn{3}{c!{\hspace{7pt}\vrule width 1.2pt\hspace{7pt}}}{\hrulefill\ \textcolor{mplorange}{\large{$d=2$}}\ \hrulefill} &
\multicolumn{1}{c}{\hrulefill\ \textcolor{mplpurple}{\large{$d=3$}}\ \hrulefill} \\
            
        \end{tabular}%
    }
    \caption{All \slh s for $q = 2$ grouped by degree $d$, with $|\mathcal{S}_d| = \binom{3}{d}$ Laplacians per degree.  
    Each column shows the Pauli decomposition (top), the Laplacian matrix (middle), and the corresponding graph (bottom), with nodes labeled by their binary index.}
    \label{fig:skeleton_laplacians}
\end{figure*}

We claim that any $\mathbf{L}_{\text{skeleton}}$ is a valid graph Laplacian matrix 
and prove it in the following \secref{subsubsec:skeleton_laplacian_hamiltonian_validity}. The toy cases of $q = 2, d \in \{1, 2, 3\}$ are illustrated in \figref{fig:skeleton_laplacians}. It can be seen that each $\{q, d, S_k\}$ configuration yields a unique \slh, although the corresponding graphs can be (and many times are) isomorphic.

\subsubsection{Validity of Skeleton Laplacian Hamiltonians}\label{subsubsec:skeleton_laplacian_hamiltonian_validity}

We now state a few simple lemmas, which we use to 
prove that the construction of  
$\mathbf{L}_{\text{skeleton}}$ in  \eqref{eq:skeleton_laplacian_construction} 
always yields 
valid graph Laplacian matrices.

\begin{lemma} \label{lemma:ix_q_off_diagonal}
    $IX_q$-matrices 
    have a zero diagonal.
\end{lemma}
\begin{proof}
    By the block structure of the Kronecker product (see, e.g.,~\cite{whitcomb2020kronecker_notes}), the i-th diagonal block of $\mathbf{A} \otimes \mathbf{B}$ for square matrices is $a_{ii}\mathbf{B}$, 
    so that:
    \begin{equation}
        \mathrm{diag}(\mathbf{A} \otimes \mathbf{B}) =
        \mathrm{diag} (\mathbf{A}) \otimes \mathrm{diag}(\mathbf{B}).
    \end{equation}
    Since $\mathrm{diag}(\mathbf{X}) = \mathbf{0}$, any Kronecker product that contains at least one $\mathbf{X}$ operator must have a zero diagonal as well. By definition, all $IX_q$-strings contain at least one $\mathbf{X}$ operator, thus they all have a zero diagonal.
\end{proof}

\begin{lemma}
\label{lemma:ix_q_permutation}
$IX_q$-matrices are permutation matrices,
i.e., matrices with exactly one entry equal
to $1$ in each row and column, and zeros elsewhere.
\end{lemma}
\begin{proof}
    It is easy to see that $\mathbf{I}$ and $\mathbf{X}$ (see \eqref{eq:pauli_matrices})
    are both permutation matrices. The Kronecker product of permutation matrices yields a permutation matrix \cite{whitcomb2020kronecker_notes}.
\end{proof}

\begin{lemma} \label{lemma:ix_q_sum}
    The sum of all $IX_q$-matrices yields the matrix $\mathbf{J}_{2^q} - \mathbf{I}_{2^q}$, where $\mathbf{J}_{2^q}$ is the all-ones matrix of dimensions $2^q \times 2^q$.
\end{lemma}
\begin{proof}
    First, 
    \begin{equation}
        \label{eq:ix_j_2}
        \mathbf{I} + \mathbf{X} = \begin{bmatrix}
            1 & 0 \\
            0 & 1
        \end{bmatrix} + \begin{bmatrix}
            0 & 1 \\
            1 & 0
        \end{bmatrix} = \begin{bmatrix}
            1 & 1 \\
            1 & 1
        \end{bmatrix} = \mathbf{J}_2.
    \end{equation}
    By the distributive property of the Kronecker product \cite{whitcomb2020kronecker_notes}, we can write:
    \begin{equation}
        \label{eq:ix_q_sum}
        \sum_{
            \mathbf{P} \in \{\mathbf{I, X}\}^{\otimes{q}}
        } \mathbf{P} = 
        \bigotimes_{i = 1}^q \big( \mathbf{I + X} \big),
    \end{equation}
    e.g.,  
    for $q = 2$ \eqref{eq:ix_q_sum} yields $\mathbf{II + IX + XI + XX}$. 
    Then by combining \eqref{eq:ix_j_2} and \eqref{eq:ix_q_sum}, and since $\mathbf{J}_2^{\otimes q} = \mathbf{J}_{2^q}$, we obtain:
    \begin{equation}
        \sum_{
            \mathbf{P} \in \{\mathbf{I, X}\}^{\otimes{q}}
        } \mathbf{P} = \mathbf{J}_{2^q}
        \implies
        \sum_{
            \mathbf{P} \in IX_q
        } \mathbf{P} = \mathbf{J}_{2^q} - \mathbf{I}_{2^q}.
    \end{equation}
\end{proof}
Combining these lemmas, we obtain:
\begin{theorem}
    \slh\ matrices are valid unweighted graph Laplacians of $d$-regular graphs.
\end{theorem}
\begin{proof}
    Any Hermitian matrix that fulfills the conditions
    stated in Lemma~\ref{lemma:hamiltonian_laplacian}
    is a valid weighted graph Laplacian with
    positive edge weights.
    Since $\mathbf{L}_{\text{skeleton}}$ is constructed
    from real linear combinations of identity and
    Pauli-$\mathbf{X}$ operators, it is real and Hermitian.
    We now prove that all conditions in
    Lemma~\ref{lemma:hamiltonian_laplacian}
    hold for $\mathbf{L}_{\text{skeleton}}$ matrices.

    \begin{itemize}
        \item \condref{term_real_elements} holds
        since $\mathbf{I}$ and $\mathbf{X}$ are real and all coefficients are real. 
        \item \condref{term_positive_diagonal} and
        \condref{term_negative_off_diagonal} hold
        by construction.
        The regularity degree $d$ populates the
        main diagonal, due to the degree term
        $d\mathbf{I}^{\otimes q}$, and is nonnegative.
        The term
        $-\mathbf{A}=-\sum_{\mathbf{P}\in S_k}\mathbf{P}$
        contributes only nonpositive off-diagonal
        entries,   
        by
        \lemmaref{lemma:ix_q_off_diagonal} and
        \lemmaref{lemma:ix_q_permutation}.

        \item Since $IX_q$-matrices are permutation
        matrices with zero diagonals, by
        \lemmaref{lemma:ix_q_permutation} and
        \lemmaref{lemma:ix_q_off_diagonal},
        each contributes exactly $-1$ to every
        row and column sum of the negative
        adjacency term.
        As $S_k$ contains $d$ such matrices,
        their total contribution is $-d$.
        The diagonal term contributes $+d$,
        hence \condref{term_sum_zero} holds.
    \end{itemize}

    Finally, it follows from \lemmaref{lemma:ix_q_permutation} and
    \lemmaref{lemma:ix_q_sum} that distinct $IX_q$-matrices have disjoint supports, i.e., their nonzero entries do not overlap (otherwise, some entry of their sum $\mathbf J-\mathbf I$ would exceed $1$).
    Thus the adjacency matrix $\mathbf A=\sum_{\mathbf P\in S_k}\mathbf P$ contains only
    entries equal to $0$ or $1$, corresponding to edges of weight 1. Moreover, each row of $\mathbf A$ contains exactly $d$ ones (one from each permutation matrix in $S_k$), so the skeleton graph is $d$-regular.
    Therefore, $\mathbf{L}_{\text{skeleton}}$
    is a valid unweighted graph Laplacian of a $d$-regular graph.
\end{proof}

\subsubsection{Spectral Triviality of Skeleton Laplacian Hamiltonians}\label{subsubsec:skeleton_spectral_triviality}

As one may suspect, skeleton graphs exhibit high levels of symmetry.
Since this paper focuses on graph spectra, 
it is natural to ask whether this symmetry 
makes their spectra easier to compute than in the general case. 
Indeed, there exists an analytic formula to compute the spectrum of \slh s. An equivalent formula was derived previously in \cite{lovasz1975graph_spectra}, for the adjacency matrices of ``cube-like'' graphs (following the jargon of \cite{lovasz1975graph_spectra}), which are identical to our skeleton graphs, albeit introduced in a different notation. 

By adapting the result of \cite{lovasz1975graph_spectra} to our context and notation, we obtain the following eigenpairs of skeleton Laplacians:
\begin{equation}
    \lambda_j = d - \sum_{\mathbf{P}\in S_k} (-1)^{j\cdot B_P},
    \quad
    \ket{v_j} = \mathbf{H}^{\otimes q}\ket{j},
    \quad
    \forall\, j \in \{0,1\}^q .
    \label{eq:skeleton_eigenpairs}
\end{equation}
Here the $q$-bit string $j$ labels the $2^q = N$ eigenpairs, $B_P$ is the binary mask of $\mathbf{P}$ defined by the mapping $\mathbf{I}\to 0$, $\mathbf{X}\to 1$ (e.g., $B_{IXXX} = 0111$), and $\cdot$ denotes the standard dot product. Note that the label $j$ does not imply any ordering of the eigenvalues. Taking $\mathbf{L}_5$ from Fig.~\ref{fig:skeleton_laplacians} as an example, with $d=2$, $B_{XI}=10$ and $B_{XX}=11$, we get:
\begin{align}
    \lambda_{00} &= 2 - \left((-1)^{00\cdot10} + (-1)^{00\cdot11}\right) = 0, \nonumber\\
    \lambda_{01} &= 2 - \left((-1)^{01\cdot10} + (-1)^{01\cdot11}\right) = 2, \nonumber\\
    \lambda_{10} &= 2 - \left((-1)^{10\cdot10} + (-1)^{10\cdot11}\right) = 4, \nonumber\\
    \lambda_{11} &= 2 - \left((-1)^{11\cdot10} + (-1)^{11\cdot11}\right) = 2,
    \label{eq:L5_example}
\end{align}
which is the true spectrum of $\mathbf{L}_5$.

\eqref{eq:skeleton_eigenpairs} follows directly from the Pauli structure of $\mathbf{L}_{\text{skeleton}}$. Since $\mathbf{H}\mathbf{X}\mathbf{H} = \mathbf{Z}$, conjugating the skeleton Laplacian by the Hadamard transform  gives
\begin{equation}
    \mathbf{H}^{\otimes q}\,\mathbf{L}_{\text{skeleton}}\,\mathbf{H}^{\otimes q}
    = d\,\mathbf{I}^{\otimes q} - \sum_{\mathbf{P}\in S_k} \mathbf{Z}^{B_P}, 
    \label{eq:skeleton_hadamard}
\end{equation}
which is diagonal in the computational basis, since $\mathbf{Z}^{B_P}\ket{j} = (-1)^{j\cdot B_P}\ket{j}$. Its diagonal entries are therefore the eigenvalues $\lambda_j$, i.e., $\mathbf{H}^{\otimes q}\,\mathbf{L}_{\text{skeleton}}\,\mathbf{H}^{\otimes q}\ket{j} = \lambda_j\ket{j}$. Multiplying both sides from the left by $\mathbf{H}^{\otimes q}$ and using $(\mathbf{H}^{\otimes q})^2 = \mathbf{I}^{\otimes q}$, we obtain $\mathbf{L}_{\text{skeleton}}\,\mathbf{H}^{\otimes q}\ket{j} = \lambda_j\,\mathbf{H}^{\otimes q}\ket{j}$. Hence the eigenvectors of $\mathbf{L}_{\text{skeleton}}$ are $\mathbf{H}^{\otimes q}\ket{j}$, independent of $S_k$. In particular, the uniform superposition
$\mathbf{H}^{\otimes q}\ket{0}^{\otimes q}$
is an eigenvector corresponding to
the zero eigenvalue.

Thus far, we have formalized a method to encode exponentially large skeleton graphs as quantum Hamiltonians with high efficiency. However, these graphs are spectrally trivial. To bypass this limitation, we next propose a mechanism to potentially transition from the spectrally trivial regime into a non-trivial one in a polynomial number of steps.

\subsection{
From Skeletons to Non-Trivial Laplacian Hamiltonians: An Efficient Construction
}
\label{subsec:embedded_laplacian_hamiltonians}

We now introduce a method for generating graph Laplacian Hamiltonians that builds upon the skeleton Laplacian Hamiltonian formalism to address the challenge of spectral triviality while maintaining an efficient Pauli decomposition. The central idea is to \textit{embed} a set of small random local graphs into a larger global structure, using the skeleton graph as the underlying structural backbone.

To that end, we use the standard basis operators, which form a basis for the space of real $2 \times 2$ matrices $\mathbb{R}^{2 \times 2}$ and their expansion in the Pauli matrices of \eqref{eq:pauli_matrices}:
\begin{equation}
\label{eq:outer_product_basis}
\begin{aligned}
|0\rangle\langle0| &= \tfrac12(\mathbf I+\mathbf Z), &\quad
|0\rangle\langle1| &= \tfrac12(\mathbf X+i\mathbf Y),\\
|1\rangle\langle0| &= \tfrac12(\mathbf X-i\mathbf Y), &\quad
|1\rangle\langle1| &= \tfrac12(\mathbf I-\mathbf Z).
\end{aligned}
\end{equation}
The generalization to the space of real $2^m \times 2^m$ matrices $\mathbb{R}^{2^m \times 2^m}$ is straightforward:
\begin{equation}
    \mathbb{R}^{2^m \times 2^m} = \mathrm{Span} \big\{
        |i\rangle \langle j |
    \big\}_{i,j = 0}^{2^m - 1}, 
\end{equation}
where each outer-product $|i\rangle \langle j|$ is written using the $m$-length binary form of $i$ and $j$, and is computed from the building-blocks \shorteqref{eq:outer_product_basis} as follows (see also Ref.~\cite{yoffe2025qubit}, where this decomposition is used): 
\begin{equation}
    \label{eq:computing_outer_products}
    |i\rangle \langle j | = \bigotimes_{k = m-1}^{0} |i_k\rangle \langle j_k |.
\end{equation}
Here, $i_k, j_k$ correspond to the $k$-th bit of $i$, $j$. For example:
\begin{equation}
    \begin{aligned}
    &|110\rangle\langle010|
    = |1\rangle\langle0|\otimes|1\rangle\langle1|\otimes|0\rangle\langle0|\\
    &= \Bigl( \frac{1}{2} \Bigr)^3
    \Bigl(\mathbf{X}-i\mathbf{Y}\Bigr) \otimes \Bigl(\mathbf{I}-\mathbf{Z}\Bigr) \otimes \Bigl(\mathbf{I}+\mathbf{Z} \Bigr) \\
    &= \frac{1}{8} \Bigl(\mathbf{XII}+\mathbf{XIZ}-\mathbf{XZI}-\mathbf{XZZ}\\
    & \quad \quad -\,i\mathbf{YII}-i\mathbf{YIZ}+i\mathbf{YZI}+i\mathbf{YZZ}\Bigr).
    \end{aligned}
\end{equation}

Using these building blocks, we formalize a method to efficiently generate randomized graph Laplacian Hamiltonians, corresponding to graphs with $N = 2^q$ nodes, utilizing $q$ qubits and $\mathcal{O}(\mathrm{poly}(q))$ Pauli strings. Note that the graph construction is randomized but structurally constrained: the resulting graphs are neither fully deterministic nor fully unstructured. The procedure comprises three steps, which we outline next.

\subsubsection{First Step: Randomly Generating Single-Edge $m$-Local Laplacians}

We begin by generating $m$-local  randomly sampled Laplacians, each representing a graph on $2^m$ nodes with a single edge of positive weight $w$. By requiring $m=\mathcal{O}(\log q)$, 
we ensure that these $m$-local structures are exponentially smaller than the global $2^q$-node graph we eventually aim to represent. 
Formally, for an edge of weight $w$ connecting nodes $r_1$ and $r_2$ the $m$-local Laplacians take the form:
\begin{align} \label{eq:unscaled_laplacian_perturbation}
    & \mathbf{L}_{\text{local}}(r_1, r_2, w) = \\
    & w \bigl(
        |r_1\rangle\langle r_1|
        - |r_1\rangle\langle r_2|
        - |r_2\rangle\langle r_1|
        + |r_2\rangle\langle r_2|
    \bigr), \notag
\end{align}
where nodes $r_1\neq r_2$ are sampled uniformly from the $2^m$ possible nodes, and the edge weight $w$ is uniformly sampled from a predefined positive interval $w_{\text{range}} = [w_{\text{min}}, w_{\text{max}}]$:
\begin{align}\label{eq:uniform_sampling_w_r1_r2}
    r_1, r_2 &\sim \mathrm{Uniform}\{0, 1, \dots, 2^m - 1\}, \quad r_1 \neq r_2 \\
    w &\sim \mathrm{Uniform}[w_{\min}, w_{\max}], \quad w_{\max} > w_{\min} > 0. \notag
\end{align}
The positive weight interval is consistent with our restriction to standard weighted graph Laplacians and ensures that each sampled local edge contributes a
positive semidefinite Laplacian.

As an example, let $m = 2$, $r_1 = 0 = 00_2$, $r_2 = 2 = 10_2$, $w = 0.5$, so:
\begin{align} \label{eq:demo_unscaled_laplacian_perturbation}
    \mathbf{L}_{\text{local}}(0, 2, 0.5) = 0.5(
        | 00 \rangle \langle 00 | - 
        | 00 \rangle \langle 10 | - \\
        | 10 \rangle \langle 00 | +
        | 10 \rangle \langle 10 |
    ) = \frac{1}{2} \begin{bmatrix}
        1 & 0 & -1 & 0 \\
        0 & 0 & 0 & 0 \\
        -1 & 0 & 1 & 0 \\
        0 & 0 & 0 & 0
    \end{bmatrix}. \notag
\end{align}

\begin{figure*}[t!]
    \centering
    \subfloat[\textbf{START: The skeleton graph ($q=4$)}]    {\includegraphics[width=0.18\linewidth]{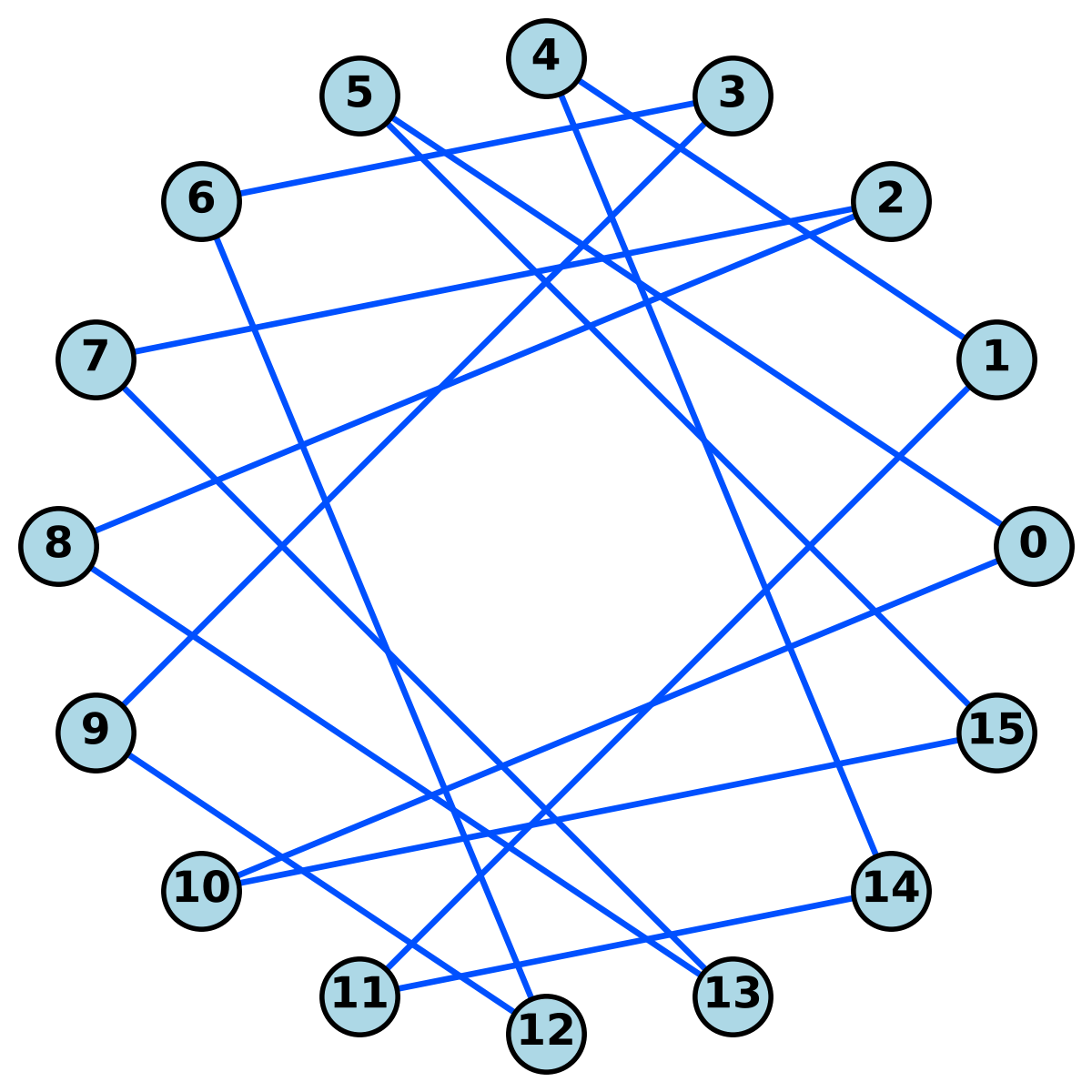}
    \label{fig:sub_a}
    }\subfloat[\textbf{Local ($m=2$)}]
    {\includegraphics[width=0.18\linewidth]{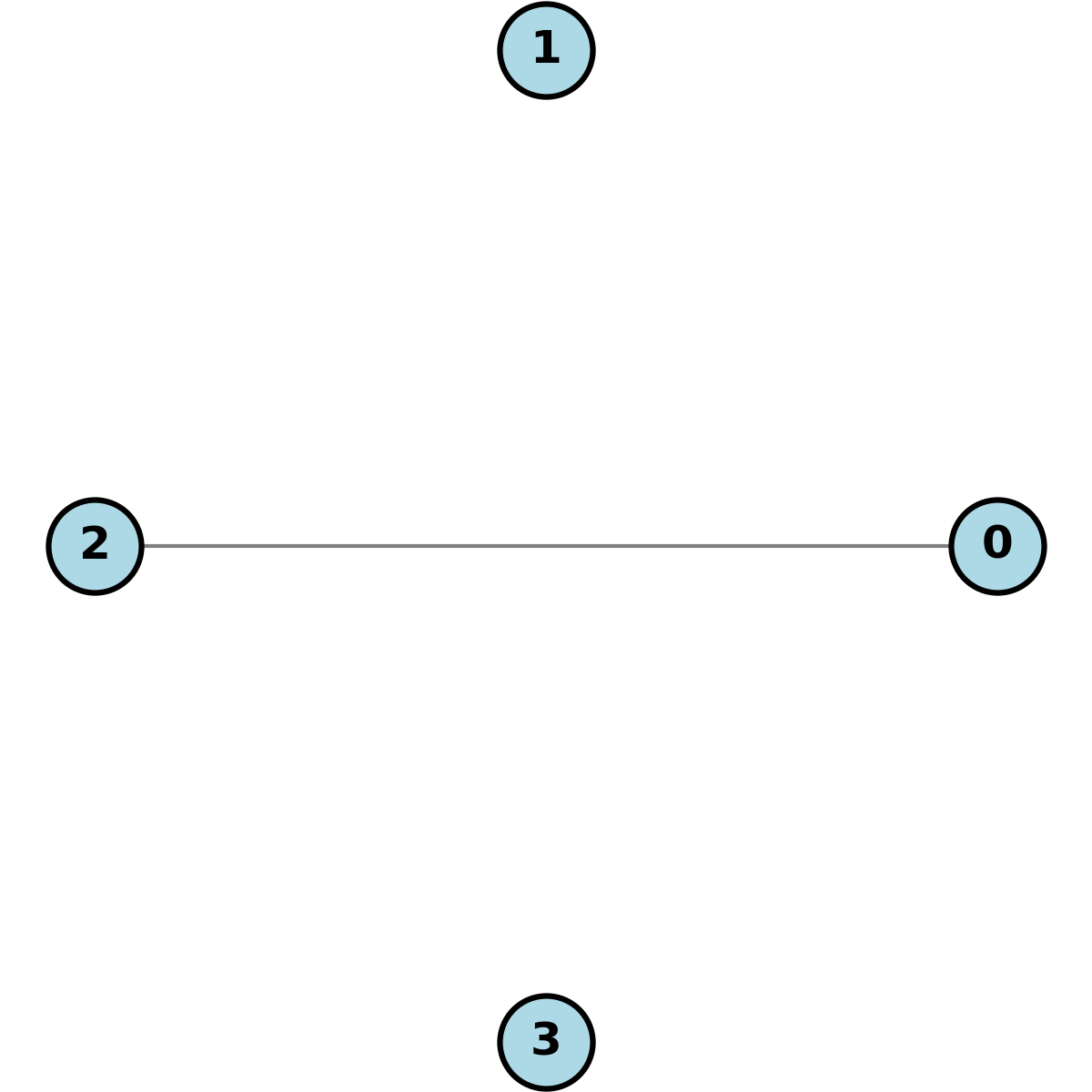}
    \label{fig:unscaled_local_perturbation}
    }
    \subfloat[\textbf{Scaled local ($q=4$)}]
    {\includegraphics[width=0.18\linewidth]{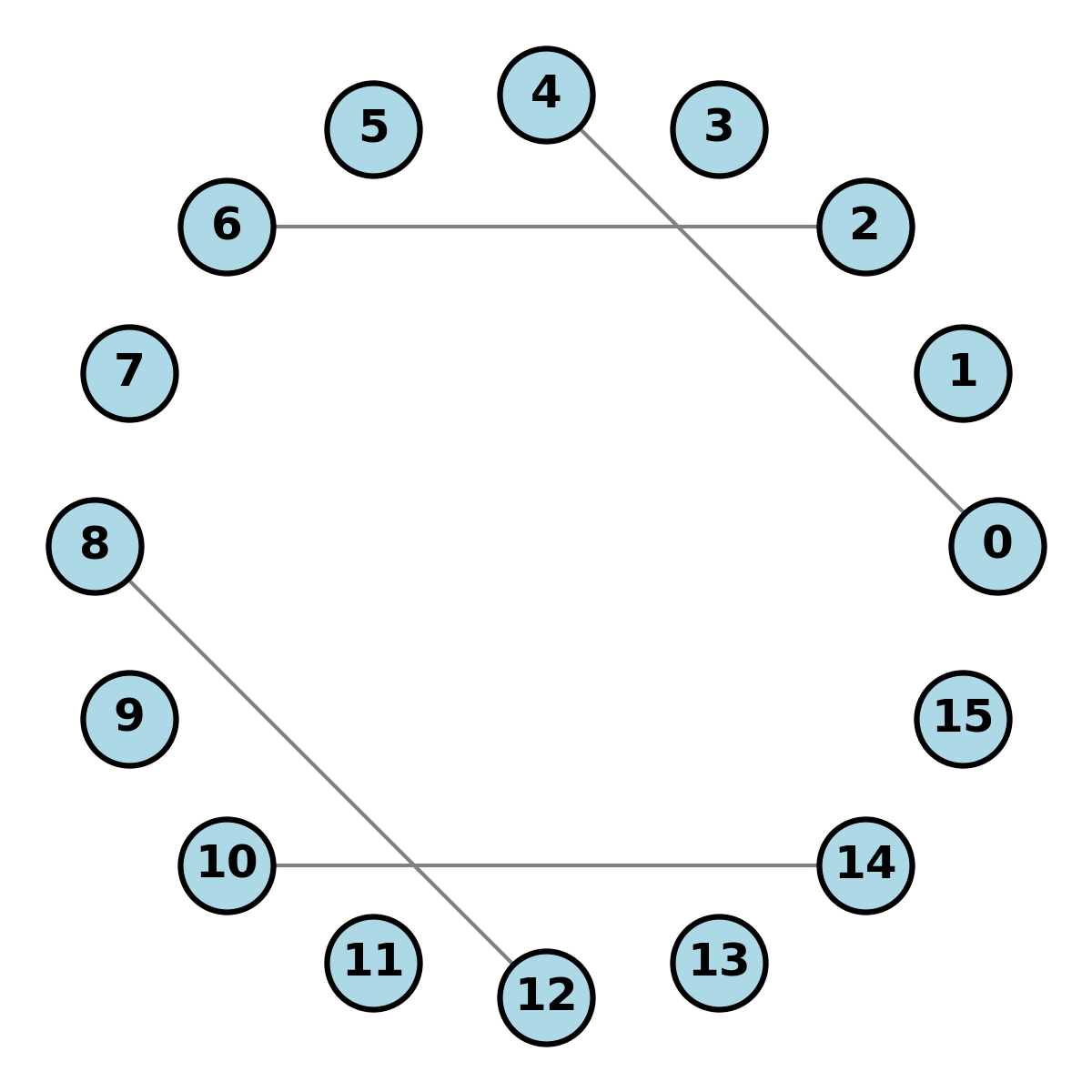}
    \label{fig:scaled_local_perturbation}
    }
    \subfloat[\textbf{Three scaled augmentations combined}]
    {\includegraphics[width=0.18\linewidth]{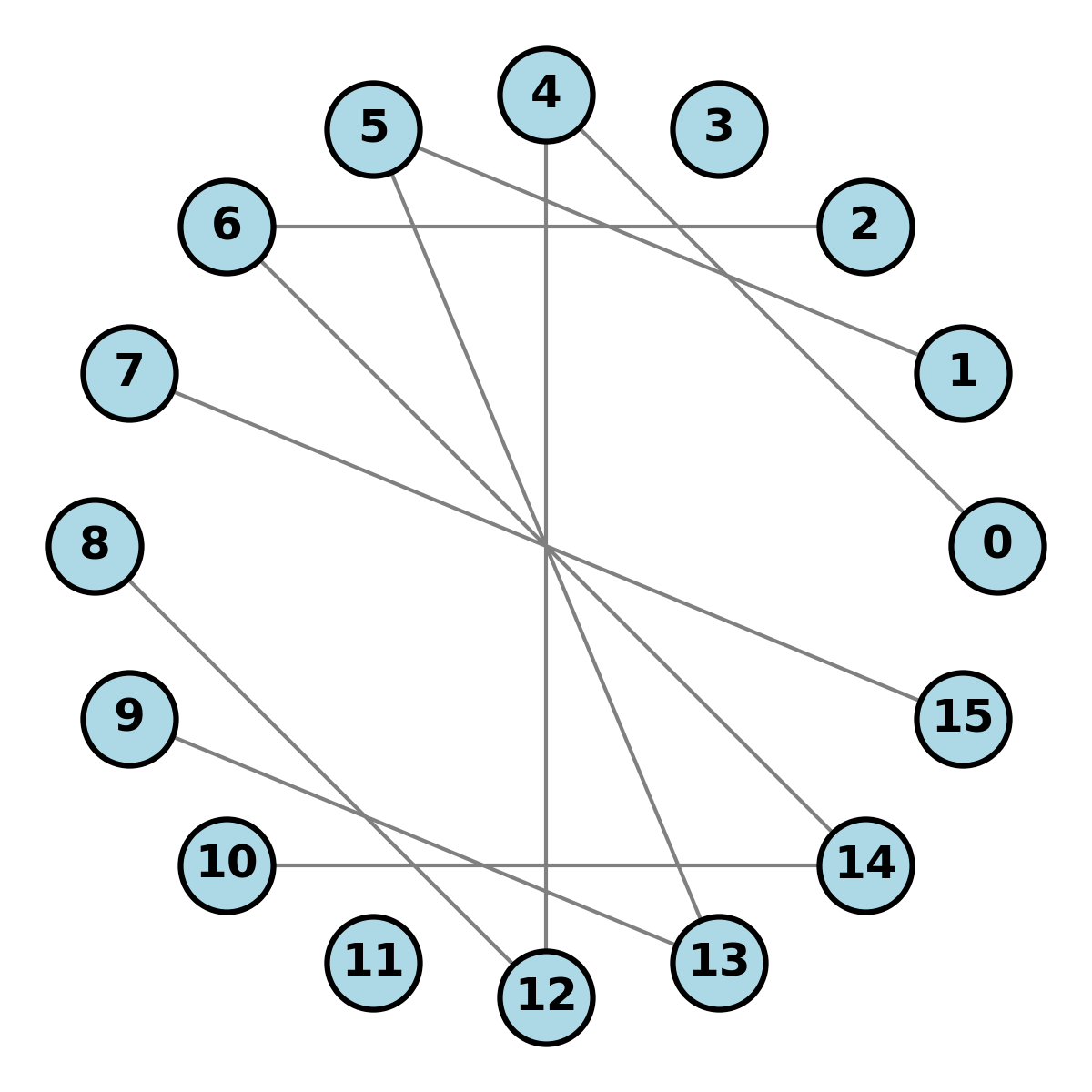}
    \label{fig:sub_d}
    } 
    \subfloat[\textbf{END: Randomly augmented graph (a+d)}]
    {\includegraphics[width=0.18\linewidth]{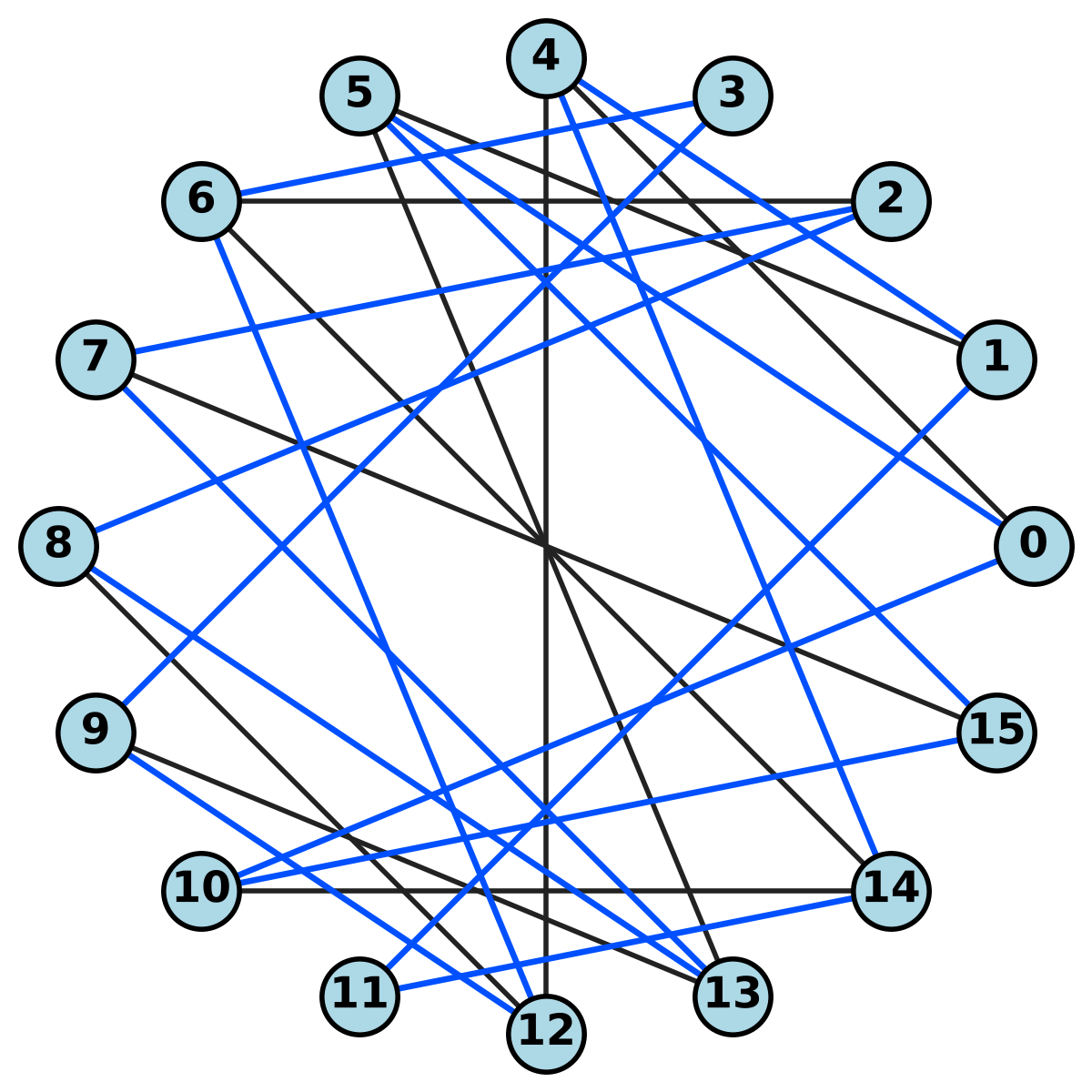}
    \label{fig:sub_e}
    }
    \caption[\textbf{The augmentation process}]{\protect\textbf{The augmentation process.} \textbf{(a)} The skeleton graph used as the structural backbone, with $q=4$ and $N=2^q=16$ nodes. \textbf{(b)} 
    The local graph represented by $\mathbf{L}_{\text{local}}(r_1=0=00_2,r_2=2=10_2,0.5)$ from \eqref{eq:demo_unscaled_laplacian_perturbation}, with Pauli
decomposition $\mathbf{L}_{\text{local}} = 0.25(\mathbf{I}_1\mathbf{I}_0+\mathbf{I}_1\mathbf{Z}_0
-\mathbf{X}_1\mathbf{I}_0-\mathbf{X}_1\mathbf{Z}_0)$. 
    \textbf{(c)} 
    The scaled graph following \eqref{eq:scaled_perturbation_L_s} for $q=4$ and $T=(t_0=0,t_1=2)$, with Pauli
decomposition $\mathbf{L}_{\text{scaled}} = 0.25(\mathbf{I}_3\mathbf{I}_2\mathbf{I}_1\mathbf{I}_0
+\mathbf{I}_3\mathbf{I}_2\mathbf{I}_1\mathbf{Z}_0
-\mathbf{I}_3\mathbf{X}_2\mathbf{I}_1\mathbf{I}_0
-\mathbf{I}_3\mathbf{X}_2\mathbf{I}_1\mathbf{Z}_0)$.

    \textbf{(d)} The graph resulting from adding three independently sampled augmentations, each scaled as in (c). \textbf{(e)} The final \rop \ graph, obtained by combining the skeleton from (a) with the three augmentations in (d).}
    \label{fig:scaling_perturbation_process}
\end{figure*}

The result is a valid graph Laplacian matrix representing a single $0.5$-weighted edge between nodes $0$ and $2$, with nodes $1$ and $3$ remaining isolated. The corresponding graph is shown in \figref{fig:unscaled_local_perturbation}. The following theorem proves that such a construction of $\mathbf{L}_{\text{local}}$ always yields valid graph Laplacians.

\begin{theorem}\label{theorem:L_p_laplacians}
    $\mathbf{L}_{\text{local}}$ matrices constructed as in \eqref{eq:unscaled_laplacian_perturbation} are valid weighted graph Laplacians.
\end{theorem}
\begin{proof}
    By construction, a matrix $\mathbf{L}_{\text{local}}$ is real since $w\in \mathbb{R}$, and symmetric since $| r_1 \rangle \langle r_2 | = (| r_2 \rangle \langle r_1 |)^{\dagger}$, satisfying \condref{term_real_elements}. The nonzero entries of \eqref{eq:unscaled_laplacian_perturbation} consist solely of diagonals $L_{r_1,r_1} = L_{r_2,r_2} = w > 0$ and off-diagonals $L_{r_1,r_2} = L_{r_2,r_1} = -w < 0$, fulfilling \condref{term_positive_diagonal} and \condref{term_negative_off_diagonal}. Finally, because each nonzero row and column contains exactly one $+w$ and one $-w$, these entries cancel, confirming \condref{term_sum_zero}. Thus, $\mathbf{L}_{\text{local}}$ is a valid graph Laplacian. 
\end{proof}

Decomposing each outer product 
$|r_1\rangle\langle r_2|$
into Pauli strings requires exactly $2^m$ terms, by definition of \eqref{eq:outer_product_basis} and \eqref{eq:computing_outer_products}. At first glance, \eqref{eq:unscaled_laplacian_perturbation} suggests that expressing the Laplacian $\mathbf{L}_{\text{local}}$ would require $4 \cdot 2^m$ Pauli strings. However, many terms cancel or merge when the outer products are combined. Consequently, the number of Pauli strings required to represent each $\mathbf{L}_{\text{local}}$ is exactly $2^m$, as proved in the following lemma.

\begin{lemma} \label{lemma:L_m_experssible_2_power_m_paulis}
    Any $\mathbf{L}_{\text{local}}$ graph Laplacian is expressible as a linear combination of exactly $2^m$ distinct Pauli strings.
\end{lemma}
\begin{proof}
The diagonal terms
$|r_1\rangle\langle r_1|$ and $|r_2\rangle\langle r_2|$ 
are represented by the Pauli expansions $2^{-m} \bigotimes_{k=m-1}^0 (\mathbf{I}_k \pm \mathbf{Z}_k)$. Both expansions comprise the same $2^m$ strings, though their signs may differ: a string's sign flips if it contains an odd number of $\mathbf{Z}$ operators at positions where the binary representation of
$r_1$ and $r_2$ 
differ. Since exactly half of all $\{\mathbf{I,Z}\}^{\otimes m}$ strings contain an odd number of $\mathbf{Z}$ operators on the (non-empty) set of positions where 
$r_1$ and $r_2$ 
differ, these strings cancel out, whereas the other half merge. Consequently, the sum
$\ket{r_1}\bra{r_1} + \ket{r_2}\bra{r_2}$
is represented by $2^m/2$ distinct Pauli strings.

The off-diagonal terms are the adjoints of one another, 
$\ket{r_1}\bra{r_2} = (\ket{r_2}\bra{r_1})^{\dagger}$, 
and are thus composed of the same $2^m$ Pauli strings. The two expansions only differ in sign for strings with an odd number of $\mathbf{Y}$ operators. Hence, half of the strings cancel out while the other half merge, resulting in $2^m/2$ Pauli strings.

Because the diagonal sum consists strictly of $\{\mathbf{I, Z}\}$ strings and the off-diagonal sum consists of strings containing $\mathbf{X}$ or $\mathbf{Y}$ at every position where $r_1$ and $r_2$ differ (at least one such position exists), these two sets of Pauli strings are disjoint. Consequently, the number of unique Pauli strings needed to express each $\mathbf{L}_{\text{local}}$ Laplacian is $2^m / 2 + 2^m / 2 = 2^m$.

Moreover, each surviving Pauli string results
from combining two contributions of magnitude
$w/2^m$. Therefore, all nonzero coefficients
satisfy $|\alpha_\ell|=w/2^{m-1}$,
although their signs may differ.
\end{proof}

\subsubsection{Second Step: Random Scaling}

The second step of the method is to perform a random ``scaling'' of $\mathbf{L}_{\text{local}}$ to the dimension of the skeleton graph $N = 2^q$, as described next.

Let
\begin{align}
    T = (t_0, t_1, \ldots, t_{m-1}) 
\end{align}
be a sequence of $m$ distinct qubit indices sampled uniformly at random from $\{0, 1, \dots, q-1\}$. 
Consider also the Pauli decomposition of $\mathbf{L}_{\text{local}}$ (see  \lemmaref{lemma:L_m_experssible_2_power_m_paulis}):
\begin{align} \label{eq:pauli_decomposition_L_local}
    \mathbf{L}_{\text{local}} = \sum_{\ell=1}^{2^m} \alpha_\ell \mathbf{Q}_{\ell},
\end{align}
where $\mathbf{Q}_{\ell}$ are $m$-length Pauli strings, and $\alpha_{\ell}$ are the corresponding coefficients. 
The Pauli strings can be decomposed into their Kronecker products:
\begin{align} \label{eq:pauli_and_kronecker_decomposition_L_local}
    \mathbf{L}_{\text{local}} = \sum_{\ell=1}^{2^m} \alpha_\ell 
    \bigotimes_{j=m-1}^{0} \mathbf{Q}_{\ell}^{(j)},
\end{align}
where $\mathbf{Q}_{\ell}^{(j)}$ is the $j$-th Pauli operator of the Pauli string. For example, let  $\mathbf{Q}_{\ell} = \mathbf{XYZ}$, then $\mathbf{Q}_{\ell}^{(0)} = \mathbf{Z}$, $\mathbf{Q}_{\ell}^{(1)} = \mathbf{Y}$, $\mathbf{Q}_{\ell}^{(2)} = \mathbf{X}$.

The scaled Laplacian $\mathbf{L}_{\text{scaled}}$ is then defined by inserting identity operators at all inactive qubit positions, so that the $m$ active qubits are interleaved with the $q-m$ inactive ones: 
\begin{align} \label{eq:scaled_perturbation_L_s}
    &\mathbf{L}_{\text{scaled}} (q, m, w_{\text{range}}) = \sum_{\ell=1}^{2^m} \alpha_\ell  
    \bigotimes_{k = q-1}^{0}\hat{\mathbf{Q}}_{\ell}^{(k)}, \\
    &\hat{\mathbf{Q}}_{\ell}^{(k)} = \begin{cases} 
        \mathbf{Q}_{\ell}^{(j)}, & \text{if } k = t_j \text{ for some } t_j \in T \\
        \mathbf{I}, & \text{otherwise}
    \end{cases}, \notag
\end{align}
where the construction of each $\mathbf{L}_{\text{local}}$ (which are elementary components of this construction by \eqref{eq:pauli_decomposition_L_local} and \eqref{eq:pauli_and_kronecker_decomposition_L_local}) is determined by uniformly sampling $r_1, r_2, w$ according to \eqref{eq:uniform_sampling_w_r1_r2}. By construction, $\mathbf{L}_{\text{scaled}}$ consists of the same $2^m$ Pauli strings as $\mathbf{L}_{\text{local}}$ (Lemma \ref{lemma:L_m_experssible_2_power_m_paulis}), padded with identities. Hence, keeping the Pauli cost of each augmentation polynomial in $q$ requires $m=\mathcal{O}(\log q)$.

As an example, consider the local graph of \eqref{eq:demo_unscaled_laplacian_perturbation} (Fig.~\ref{fig:scaling_perturbation_process}b) with $m=2$, whose single edge
connects nodes $0=\ket{00}$ and $2=\ket{10}$. Its Pauli decomposition is
$\mathbf{L}_{\text{local}} = 0.25(\mathbf{I}_1\mathbf{I}_0+\mathbf{I}_1\mathbf{Z}_0
-\mathbf{X}_1\mathbf{I}_0-\mathbf{X}_1\mathbf{Z}_0)$.
To scale it up for $q=4$, we arbitrarily choose $T=(t_0=0,t_1=2)$, mapping local qubit~0 to global qubit~0 and local qubit~1 to global qubit~2,
and place identities on the inactive qubits~1 and~3, so that \eqref{eq:scaled_perturbation_L_s} gives
$\mathbf{L}_{\text{scaled}} = 0.25(\mathbf{I}_3\mathbf{I}_2\mathbf{I}_1\mathbf{I}_0
+\mathbf{I}_3\mathbf{I}_2\mathbf{I}_1\mathbf{Z}_0
-\mathbf{I}_3\mathbf{X}_2\mathbf{I}_1\mathbf{I}_0
-\mathbf{I}_3\mathbf{X}_2\mathbf{I}_1\mathbf{Z}_0)$.
Since the inactive qubits 1 and 3 carry identities, $\mathbf{L}_{\text{scaled}}$ contains one copy of the local edge for each of their $2^{q-m} = 4$ basis states. This gives 4 edges in the scaled graph, each of weight $0.5$
(\figref{fig:scaling_perturbation_process}c). Note that the entries of $T$ are qubit indices, not node labels.

Next, we show that this construction always yields valid Laplacian matrices corresponding to graphs with $2^q$ nodes and $2^{q-m}$ edges.

\begin{theorem}\label{theorem:L_p_scaled_laplacians}
    $\mathbf{L}_{\text{scaled}}$ matrices are valid weighted graph Laplacians corresponding to graphs with $2^q$ nodes and $2^{q-m}$ edges, each of weight $w$.  
\end{theorem}
\begin{proof}
    $\mathbf{L}_{\text{local}}$ matrices are valid weighted graph Laplacians by \theoremref{theorem:L_p_laplacians}.
    The validity of $\mathbf{L}_{\text{scaled}}$ follows from the Pauli decomposition structure in \eqref{eq:scaled_perturbation_L_s} and the algebraic properties of the Kronecker product \cite{whitcomb2020kronecker_notes}. We first note that in the scaled graph two nodes are connected only if they agree on every inactive qubit:
    \begin{align}\label{eq:scaled_entries}
    \bra{x}\mathbf{L}_{\text{scaled}}\ket{y}
    = \bra{x_T}\mathbf{L}_{\text{local}}\ket{y_T}\prod_{k\notin T}\delta_{x_k,y_k}, 
    \end{align}
    where $x, y$ are basis states and $x_T$ and $y_T$ are the corresponding $m$-bit strings read off the active qubits.

    \begin{enumerate}
        \item 
        By \eqref{eq:scaled_entries}, every entry of $\mathbf{L}_{\text{scaled}}$ is either zero or an entry of the real matrix $\mathbf{L}_{\text{local}}$ $\implies$ \condref{term_real_elements} holds.

        \item For $x=y$, \eqref{eq:scaled_entries} gives $\bra{x_T}\mathbf{L}_{\text{local}}\ket{x_T}$, a diagonal entry of $\mathbf{L}_{\text{local}}$, which is nonnegative
        $\implies$ \condref{term_positive_diagonal} holds.

        \item For $x\neq y$, either $x$ and $y$ differ on an inactive qubit, in which case the entry vanishes, or they agree on all inactive qubits, in which case $x_T\neq y_T$ and the entry is an off-diagonal entry of $\mathbf{L}_{\text{local}}$, which is nonpositive
        $\implies$ \condref{term_negative_off_diagonal} holds. 

        \item 
        Let $\mathbf{1}_a$ denote the all-ones vector of dimension $a$. By writing $\mathbf{1}_{2^q} = \bigotimes_{k=q-1}^{0} \mathbf{1}_2$ and applying the mixed-product property \cite{whitcomb2020kronecker_notes} to each term in the sum of \eqref{eq:scaled_perturbation_L_s}, the following matrix-vector multiplication evaluates to:
        \begin{align}
            \mathbf{L}_{\text{scaled}}\,\mathbf{1}_{2^q}
            = \sum_\ell \alpha_\ell \bigotimes_{k=q-1}^{0} \bigl(\hat{\mathbf{Q}}_{\ell}^{(k)}\,\mathbf{1}_2\bigr).
        \end{align}
        At inactive positions,  $\hat{\mathbf{Q}}_{\ell}^{(k)} = \mathbf{I}$, so $\hat{\mathbf{Q}}_{\ell}^{(k)}\,\mathbf{1}_2 = \mathbf{1}_2$ independently of $\ell$; these factors pull out of the sum, leaving $\mathbf{L}_{\text{local}}\,\mathbf{1}_{2^m}$ at the active positions:
        \begin{align}
            \mathbf{L}_{\text{scaled}}\,\mathbf{1}_{2^q}
            = \Bigl(\bigotimes_{k \notin T} \mathbf{1}_2\Bigr) \otimes \underbrace{\mathbf{L}_{\text{local}}\,\mathbf{1}_{2^m}}_{=\,\mathbf{0}} = \mathbf{0}, 
        \end{align} 
        i.e., every row sums to zero.  Since $\mathbf L_{\text{scaled}}$ is real and Hermitian, it is symmetric, so every column also sums to zero $\implies$ \condref{term_sum_zero} holds.        
    \end{enumerate}

Finally, $\mathbf{L}_{\text{scaled}}$ acts on $q$ qubits and is therefore a $2^q\times 2^q$ matrix,
i.e., it describes a graph on $2^q$ nodes. $\mathbf{L}_{\text{local}}$ has a single edge $(r_1,r_2)$.
Tensoring each Pauli string with the identity at an inactive qubit position doubles the
number of edges. Since $\mathbf{L}_{\text{scaled}}$ is obtained from
$\mathbf{L}_{\text{local}}$ by tensoring with the identity at the $q-m$ inactive positions, it
describes a graph with $2^q$ nodes and exactly $2^{q-m}$ edges, each of weight $w$.
\end{proof}

\subsubsection{Third Step: Embedding $\mathcal{O}(\mathrm{poly}(q))$ Scaled Laplacians Into The Global Skeleton Graph}
\label{sec:third_step}

In the third and final step, we combine the skeleton Laplacian $\mathbf{L}_{\text{skeleton}}$ with $n_a$
independently sampled scaled Laplacians. 
This leads to the full augmented graph Laplacian:
\begin{align}\label{eq:randomly_perturbed_laplacian}
    & \mathbf{L}_{\text{augmented}}(q, d, S_k, n_a, m, w_{\text{range}}) = \\
    & \mathbf{L}_{\text{skeleton}}(q, d, S_k) + \sum_{j=1}^{n_a} \mathbf{L}_{\text{scaled}}^{(j)}(q, m, w_{\text{range}}), \notag
\end{align}
where as defined above, $q$ is the number of qubits, corresponding to $N=2^q$ nodes, $d$ is the degree of the skeleton graph, $S_k$ is the subset of $IX_q$-strings, $n_a$ is the number of scaled Laplacian augmentations, $m$ is the number of qubits on which each local Laplacian acts,
and $w_{\text{range}}$ is the range of the edge-weight (in principle, one could use a different locality $m$ and weight range per augmentation).
Since $\mathbf{L}_{\text{augmented}}$ is a sum of 
valid weighted Laplacian matrices, it is itself a valid weighted Laplacian of the union graph, in which coinciding edges merge and their weights add.
The full augmentation process is illustrated in Fig.~\ref{fig:scaling_perturbation_process}.

The Pauli cost of $\mathbf{L}_{\text{augmented}}$ follows directly from its construction. The skeleton term contributes $d+1$ Pauli strings, and each augmentation term $\mathbf{L}_{\text{scaled}}$ contributes $2^m$ strings (by \lemmaref{lemma:L_m_experssible_2_power_m_paulis}), one of which is the identity $\mathbf I^{\otimes q}$, already counted in the skeleton term. Hence the total Pauli count is at most $d + 1 + n_a(2^m-1)$. For fixed $d$ and $m=\mathcal{O}(\log q)$, the construction is therefore efficient in $q$ when $n_a = \mathcal{O}(\mathrm{poly}(q))$.

The crucial question is thus whether such an efficient construction suffices to make the resulting Laplacian spectrum non-trivial. A necessary condition is breaking the Hadamard diagonalizability of the skeleton (Sec.~\ref{subsubsec:skeleton_spectral_triviality}): augmentations with $m=1$, which reduce to weighted skeleton terms $w(\mathbf I-\mathbf X_t)$, preserve it, whereas those with $m\ge2$ introduce $\mathbf{Z}$ or $\mathbf{Y}$ strings that generically break it. 
This condition, however, is not sufficient; we conjecture that polynomially many such augmentations suffice to make the spectrum non-trivial, and support this conjecture numerically in Sec.~\ref{sec:numerical_analysis}.



\section{Numerical Analysis}
\label{sec:numerical_analysis}

While \secref{subsubsec:skeleton_spectral_triviality} establishes that the spectrum of the skeleton Laplacian is trivial, this section provides numerical evidence that efficiently constructed \rop \ Laplacian Hamiltonians, namely those with 
a number of Pauli strings polynomial in $q$, have 
spectra closely resembling those of Erd\H{o}s--R\'enyi graphs (see \secref{secsec:ER_graphs}), an indication that these spectra are unlikely to admit a simple closed-form expression.

\subsection{Methodology}
\label{subsec:numerical_concepts}

\subsubsection{Spectral Comparison}
\label{subsubsec:spectral_comparison}

Since our primary goal is to develop a method for generating graphs with efficient quantum representations whose spectra are non-trivial to analyze, we first require a reliable framework to assess whether 
the resulting \rop \ Laplacian spectrum 
resembles that of graphs whose spectra are non-trivial.

To that end, we present a simple spectral comparison technique. 
Specifically, we employ graphs with the same number of nodes whose Laplacian spectra are not known to be trivial as benchmarks for our \rop \ graphs, to evaluate their spectral similarity. Since each Laplacian is real, symmetric, and positive semidefinite, its spectrum is real and nonnegative. We collect the eigenvalues into a vector sorted in ascending order, $\mathbf{\lambda}(\mathbf{L}) = (\lambda_1, \ldots, \lambda_N)$ where $0=\lambda_1 \le \lambda_2 \le \cdots \le \lambda_N$.

To quantify this comparison, we employ the Soergel distance \cite{levy2025similarity_measures}, which captures the aggregate discrepancy between two ordered Laplacian spectra. We define this measure below.

\subsubsection{Soergel Distance}
\label{subsubsec:soergel_distance}

For two real, nonnegative vectors $\mathbf{x}, \mathbf{y}$ of length $n$, the Soergel distance is defined as:

\begin{equation}
    d_{\mathrm{S}}(\mathbf{x}, \mathbf{y}) = \frac{
        \sum_{i=1}^{n} \lvert x_i - y_i \rvert
    }{
        \sum_{i=1}^{n} \max(x_i, y_i)
    }.
    \label{eq:soergel_distance}
\end{equation}

It is a normalized metric: it takes values in $[0, 1]$, with $d_{\mathrm{S}}(\mathbf{x}, \mathbf{y}) = 0$ if and only if $\mathbf{x} = \mathbf{y}$ and $d_{\mathrm{S}}(\mathbf{x}, \mathbf{y}) = 1$ if and only if the supports are disjoint (for sorted Laplacian spectra, this occurs only if one of the graphs has no edges). This boundedness makes Soergel distances directly comparable across different graph pairs, and the distance is invariant under a common rescaling of both spectra, e.g., under a uniform rescaling of all edge weights. 

\subsubsection{Erd\H{o}s--R\'enyi Graphs}
\label{secsec:ER_graphs}
Erd\H{o}s--R\'enyi (ER) graphs are a class of random graphs, in which each possible edge exists independently with a fixed probability $p$ \cite{erdos_renyi1960graphs}. 
The spectra of ER graph Laplacians have been studied extensively \cite{oghlan2007gnp_laplacian_eigenvalues, ding2010spectral}, but unlike skeleton graphs, their spectrum generally does not admit a closed-form expression. Therefore, we employ ER graphs as a benchmark with non-trivial spectrum for comparison.

For each \rop \space instance, we generate a weighted ER reference graph with the same number of nodes,   matched expected edge density, and matched expected  weight distribution, so that differences in the Soergel spectral distance $d_{\mathrm{S}}$ reflect structural correlations rather than density or weight effects. Let $E_{\mathrm{AUG}}$ and $E_{\mathrm{ER}}$ denote the edge sets of the randomly augmented graph and of its ER reference, respectively, where coinciding edges are counted once. The edge probability of the ER reference is set to 
\begin{equation}
    p = \frac{|E_{\mathrm{AUG}}|}{\binom{N}{2}},
    \label{eq:er_edge_probability}
\end{equation}
ensuring that the expected number of ER edges equals the number
of edges in the corresponding \rop \; graph,
\begin{equation}
    \mathbb{E}\left[|E_{\mathrm{ER}}|\right]
    = \binom{N}{2}p
    = |E_{\mathrm{AUG}}|.
\end{equation}
Edge weights are sampled uniformly without replacement from the list of \rop-graph edge weights; in case all weights have been used, the list is restored and sampling continues.

\subsubsection{Pauli Measures}
\label{subsubsec:pauli_measures}

Beyond the spectrum, we characterize each graph by the cost of representing its \rop \ Laplacian Hamiltonian in the Pauli basis. We report three quantities.

\paragraph{Number of Pauli strings $|P|$.}
The number of distinct Pauli strings with nonzero coefficient in the decomposition of the Hamiltonian.

\paragraph{Number of commuting groups $|P_G|$.}
The number of groups into which the Pauli strings can be partitioned such that all strings within a group mutually commute. Paulis within the same commuting group share a common eigenbasis and can be handled jointly across many algorithmic contexts. $|P_G|$ therefore 
serves as a proxy for implementation cost (e.g., the number of measurement settings).

\paragraph{Pauli ratio.}
To quantify the relative representation cost, we report the ratio of the Pauli count of the \rop\ graph to that of the Erd\H{o}s--R\'enyi benchmark:
\begin{equation}
  r_P = \frac{\lvert P \rvert_{\mathrm{AUG}}}
             {\lvert P \rvert_{\mathrm{ER}}} ,
  \label{eq:pauli_ratio}
\end{equation}
with 
$r_P \ll 1$ 
indicating a large reduction in representation cost relative to the ER graph. 

\subsection{Representative Example and Parameters}
\label{subsec:parameters tuning}

\begin{figure}[htbp]
    \centering
    \includegraphics[width=\linewidth]{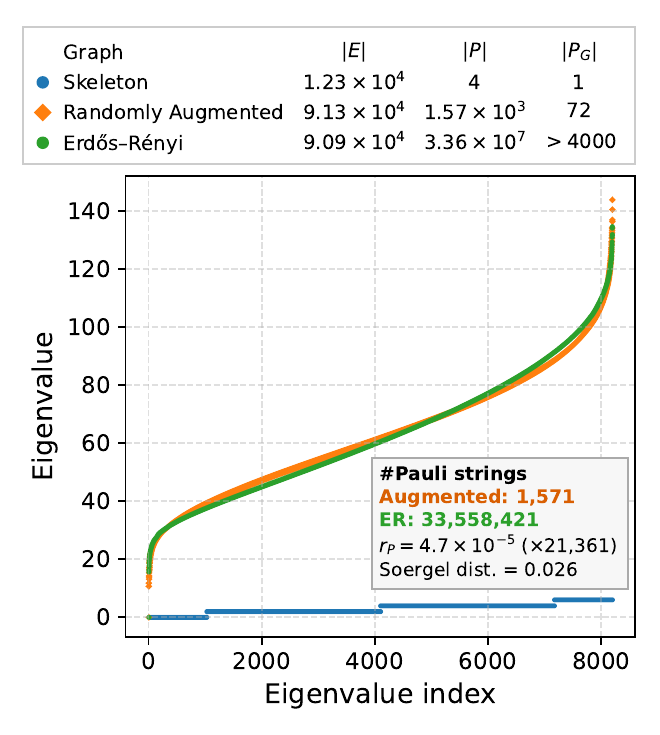}
    \caption{Spectral comparison of \rop{},  Erd\H{o}s--R\'enyi (ER) and skeleton graphs, all with $2^{13} = 8192$ nodes ($q = 13$, $d = 3$, $m = 4$, $n_a = q^2 = 169$). The \rop \ and ER spectra are similar and clearly distinct from the trivial skeleton spectrum. The \rop \ graph requires only $1{,}571$ Pauli strings ($72$ commuting groups), compared to more than $33$ million for the ER graph, yielding a Pauli ratio of $r_P \approx 5\times10^{-5}$. The ER commuting Paulis group count is a lower bound. Pauli strings with coefficients below $10^{-8}$ are not counted (neglected).}
    \label{fig:specific_configuration_spectra_comparison}
\end{figure}

We first illustrate the spectral comparison on a single graph instance.
A representative example for $q = 13$ ($2^{13} = 8192$ nodes) is shown in \figref{fig:specific_configuration_spectra_comparison}. The spectra of the \rop{} and ER graphs have a similar shape and are clearly separated from the trivial spectrum of the skeleton graph.
Remarkably, despite this spectral similarity, the \rop \ graph is generated from only $1{,}571$ Pauli strings in $72$ commuting groups, while the corresponding ER graph requires more than $33$ million Pauli strings and more than $4{,}000$
commuting groups. The latter number is a lower
bound, since a mutually commuting set of
$q$-qubit Pauli strings contains at most
$2^q$ elements.
The Pauli ratio $r_P \approx 5 \times 10^{-5}$ demonstrates  
a reduction of more than four orders of magnitude in representation cost with no significant spectral penalty.

The construction of $\mathbf{L}_{\text{augmented}}$ is governed by six parameters: the number of qubits $q$ (determining the graph size $N = 2^q$), the skeleton degree $d$, the skeleton generator set $S_k$, the augmentation locality $m$, the number of augmentations $n_a$, and the edge-weight range $[w_{\min}, w_{\max}]$. Of these, $d$ (provided it grows at most polynomially in $q$), $S_k$, and the weight range can be set arbitrarily or at random. The key parameters are $q$, $m$, and $n_a$: their interplay governs both the Pauli cost and the transition from the spectrally trivial skeleton to a non-trivial spectrum.

In what follows, we numerically study how the achievable Soergel distance behaves as a function of $m$ and $n_a$, and analyze how the number of Pauli strings required to reach a threshold Soergel distance scales with the number of qubits $q$. To that end, for each parameter combination we construct a reference ER graph, as in \figref{fig:specific_configuration_spectra_comparison}, and report the resulting Soergel distance.
Throughout the numerical experiments, we set
$w_{\min}=0.5$, $w_{\max}=5.0$, and choose
$S_k$ at random, with skeleton degree $d=3$, where each selected $IX_q$-string acts non-trivially on two or three qubits.

\subsection{Dependence on Locality ($m$)}
\begin{figure}[htbp]
    \centering
    \includegraphics[width=\columnwidth] {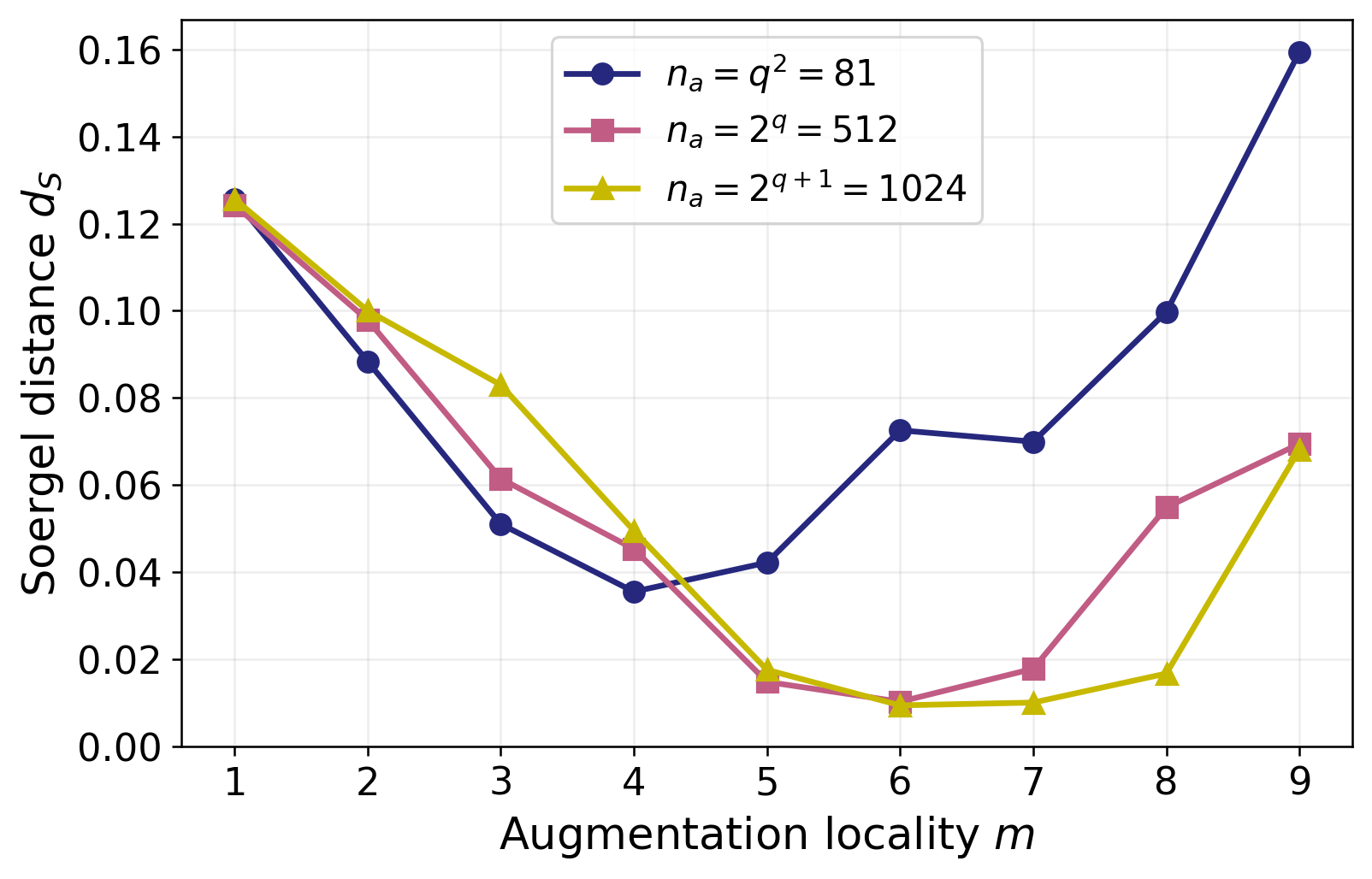}
    \caption{Soergel spectral distance $d_{\mathrm{S}}$ between \rop {} graphs and the corresponding ER
    references as a function of the augmentation locality $m$,
    for $q=9$ and skeleton degree $d=3$.
    The curves correspond to three augmentation counts: 
    $n_a=q^2$ (blue) 
    representing polynomial scaling in $q$, and $n_a=2^q$ (pink) and $2^{q+1}$ (yellow), representing exponential scaling.}
    \label{fig:optimal_locality_m_scan}
\end{figure}

The locality parameter $m$ controls both the Pauli cost of each augmentation ($2^m$ strings) and the number of edges it contributes ($2^{q-m}$). 
\figref{fig:optimal_locality_m_scan} shows the Soergel distance as a function of $m$ for $q=9$ and three augmentation counts: $n_a=q^2$, $2^q$, and $2^{q+1}$. The dependence is `U'-shaped: increasing $m$ first improves the spectral agreement with the ER reference and then degrades it. Qualitatively similar behavior is observed for other values of $q$ (not shown).

We attribute the `U' shape to two competing requirements. Since the ER reference is density-matched, a small $d_{\mathrm{S}}$ indicates that the augmented graph is nearly as unstructured as a random graph of the same density. This requires the added edges to be numerous enough to reshape the skeleton, and to be placed irregularly, i.e., without a repeating pattern, as in a random graph. However, each augmentation contributes $2^{q-m}$ identical copies of a single local edge: all copies have the same weight and connect node pairs whose bit strings differ by the same bit pattern on the same $m$ qubits. For small $m$, the added edges are therefore numerous but highly repetitive; in the extreme case $m=1$, they even preserve the analytically tractable spectrum of the skeleton (Sec.~\ref{subsec:embedded_laplacian_hamiltonians}). For large $m$, each augmentation contributes fewer copies, and hence less repetition, but also too few edges, so that at fixed $q$ and $n_a$ the skeleton edges dominate. Only intermediate values of $m$ 
therefore provide a balance between these competing effects.

\subsection{Dependence on Augmentation  Count ($n_a$)}
\label{secsec:increasing_augmentations}

\begin{figure*}[htbp]
    \centering
    \includegraphics[width=\textwidth]{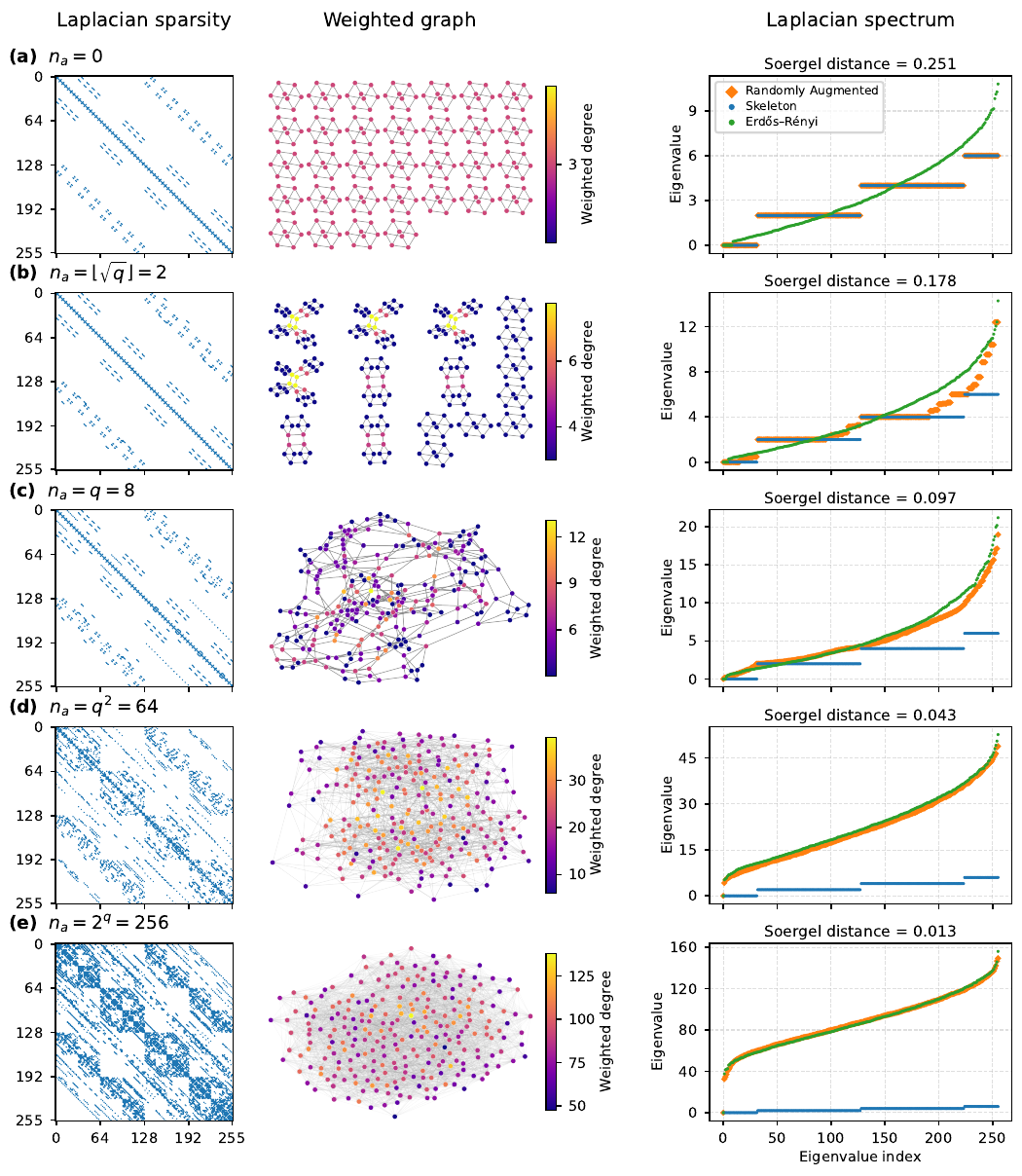}
    \caption{ Spectral evolution of the randomly augmented graph for
    $q=8$, $m=4$, and $d=3$. Each row corresponds to a different
    number of augmentations
    $n_a\in\{0,\lfloor\sqrt{q}\rfloor=2,q=8,q^2=64,2^q=256\}$.
    \textbf{Left column:} Sparsity pattern of the Laplacian matrix.
    \textbf{Center column:} Graph visualization with nodes colored by weighted degree.
    \textbf{Right column:} Sorted Laplacian spectra of the skeleton (blue),
    randomly augmented (orange), and Erd\H{o}s--R\'enyi reference (green) graphs. The Soergel distance $d_{\rm S}$ between the randomly augmented and ER spectra is given above each panel. Results are for a single random realization.}
    \label{fig:perturbations_overview}
\end{figure*}

To examine how the graph structure and spectrum evolve as the number of augmentations grows, we fix $q = 8$, $m = 4$, and $d = 3$, and vary $n_a \in \{0, \lfloor\sqrt{q}\rfloor, q, q^2, 2^q\}$. For each configuration, \figref{fig:perturbations_overview} presents the Laplacian matrix sparsity pattern (left column), the weighted graph (center column, with node color indicating weighted degree), and the sorted spectrum compared against those of the skeleton and of the ER benchmark (right column).

At $n_a = 0$ the graph is a pure skeleton graph: the Laplacian matrix consists of a few diagonal bands, the graph is $d$-regular, and the spectrum is highly degenerate and analytically computable. As $n_a$ increases, the Laplacian matrix becomes denser, the graph becomes more irregular and eventually connected, and the spectrum broadens toward the smooth ER curve. By $n_a = q^2$ the spectrum closely follows the ER benchmark ($d_{\rm S} \approx 0.04$); increasing $n_a$ further to $2^q$ lowers the distance (to $d_{\rm S}\approx 0.01$), but exceeds the polynomial augmentation budget.

\subsection{Joint Dependence on Locality  ($m$) and Augmentation Count ($n_a$)}
\label{secsec:increasing_locality_and_augmentations}

We now turn to the joint influence of the number of augmentations $n_a$ and their locality $m$ on the Soergel distance. 
As shown in Sec.~\ref{subsec:embedded_laplacian_hamiltonians}, preserving a polynomial Pauli
representation requires the number of augmentations to
scale polynomially with $q$ and the augmentation
locality to satisfy $m=\mathcal{O}(\log q)$. Here and below we restrict the number of augmentations to $n_a \leq q^2$, as a representative polynomial budget, and the augmentation locality to $2\leq m\leq \lceil \log_2q\rceil$ ($m\ge2$ being necessary to break the Hadamard diagonalizability of the skeleton); together, these define the favorable window we use.

\begin{figure*}
    \centering   \includegraphics[width=0.6\linewidth]{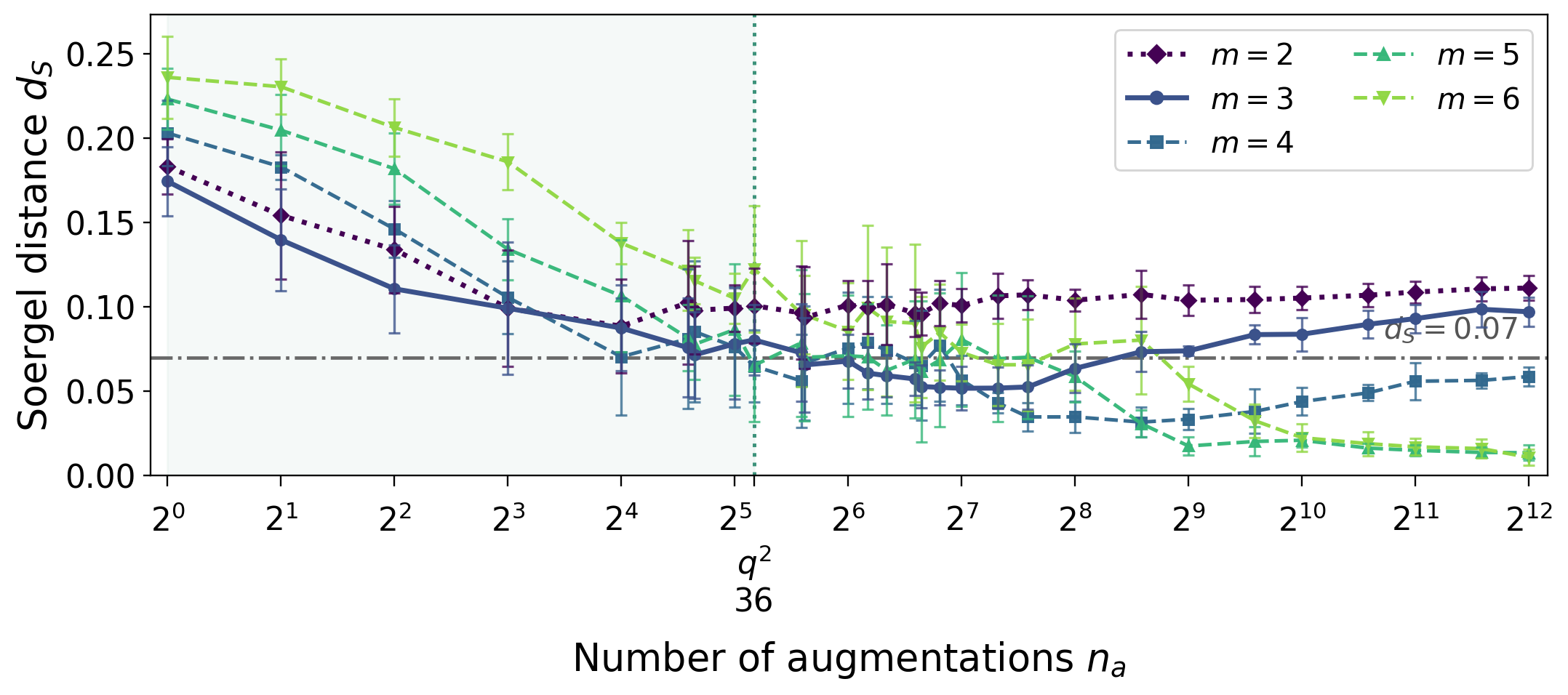}
    \caption{
    Soergel distance $d_{\mathrm{S}}$ between randomly
    augmented skeleton graph Laplacians and weighted
    ER reference Laplacians as a
    function of the number of augmentations $n_a$,
    for $q=6$, skeleton degree $d=3$,
    and augmentation localities $m=2,\ldots,6$.
    Curves represent the mean over five independent
    graph realizations, with error bars indicating
    one sample standard deviation.
    The horizontal axis is logarithmic (base $2$),
    extending to $n_a=2^{12}$.
    The vertical dotted line marks $n_a=q^2=36$,
    and the shaded region indicates the augmentation
    budget $n_a\leq q^2$.
    The dash-dotted horizontal line marks
    $d_{\mathrm{S}}=0.07$, the empirical threshold
    adopted in the subsequent experiments.
    The localities $m=2$ and $m=3$ constitute the
    selected favorable window, while larger localities
    are included for comparison.
    }
    \label{fig:q=6}
\end{figure*}

\figref{fig:q=6} presents the Soergel
distance for $q=6$ and skeleton degree $d=3$,
averaged over five independent realizations of the \rop{} and corresponding ER graphs.  We observe that for sufficiently large $n_a$, increasing the augmentation locality $m$ generally improves the spectral agreement, although at the cost of a larger
Pauli decomposition. In particular, within the selected favorable 
window ($m\in\{2,3\}$ for $q=6$), the $m=2$ construction retains
a relatively large spectral discrepancy, whereas
$m=3$ achieves substantially better agreement,
reaching a Soergel distance of approximately $0.07$
with a number of augmentations smaller than $q^2$.

We adopt this distance, $\varepsilon=0.07$, as an empirical threshold for sufficient spectral agreement with the ER reference, and regard configurations with $d_{\mathrm{S}}<\varepsilon$ as satisfying it. This threshold is an operational choice rather than a fundamental criterion: it serves as a fixed reference for comparing Pauli costs consistently across graph sizes. Importantly, the conclusions below do not hinge on this specific value: the minimal-distance configurations of \secref{sec:spectral_evolution_increasing_q}, selected without any threshold, reach even smaller distances with a similarly large reduction in Pauli cost relative to the ER reference.

\begin{figure*}
    \centering
    \includegraphics[width=0.65\linewidth]{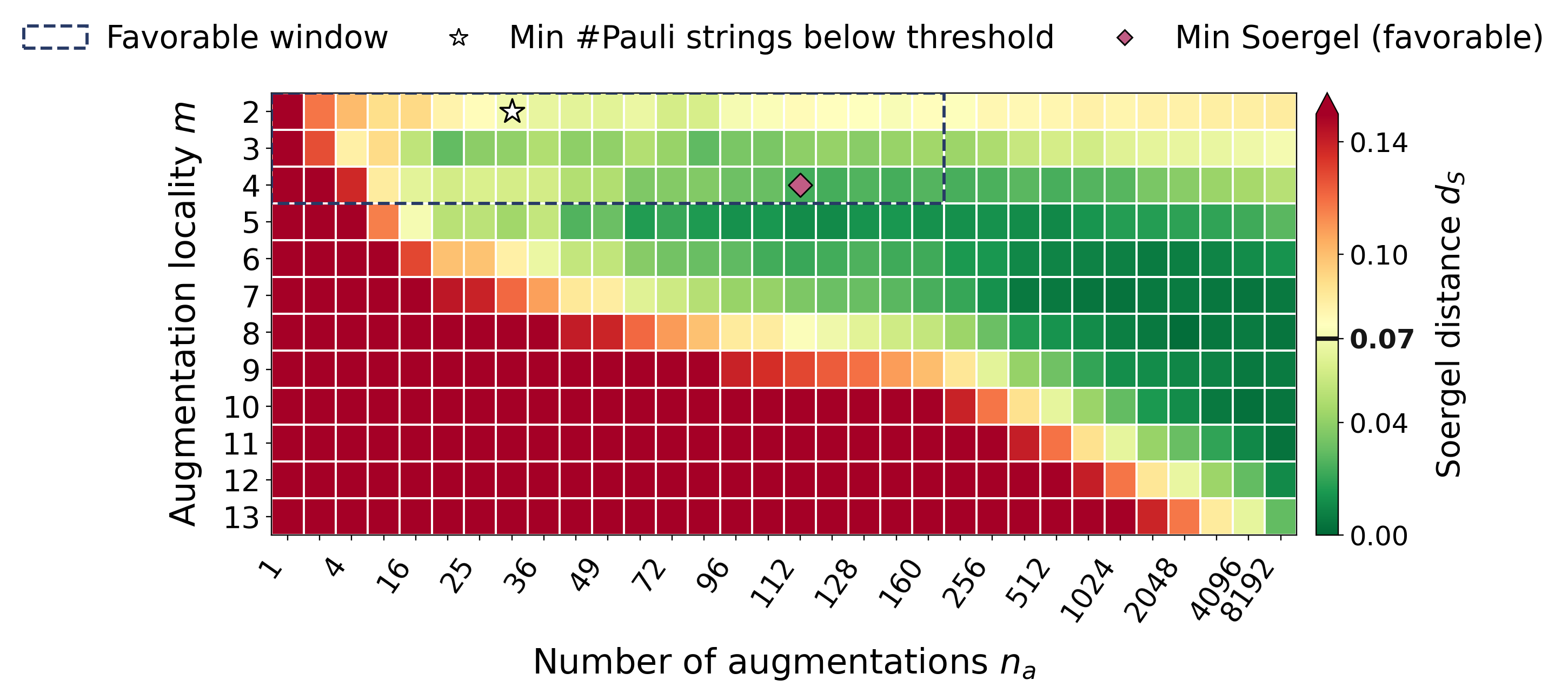}
    \caption{The Soergel distance $d_{\mathrm{S}}$ between
    the spectra of randomly augmented skeleton
    graph Laplacians and weighted ER reference
    Laplacians for $q=13$ and skeleton degree
    $d=3$, shown as a function of the augmentation
    locality $m$ and the number of augmentations
    $n_a$ (green indicates a smaller distance,
    i.e., better agreement). The $n_a$ axis is non-uniform: columns are equally spaced but correspond to a dense grid for $n_a\le q^2$ and to powers of two, $n_a=2^8,\ldots,2^{13}$, beyond it. 
    The bold tick at $d_{\mathrm{S}}=0.07$ on the colorbar marks the empirical Soergel distance threshold established in Sec.~\ref{secsec:increasing_locality_and_augmentations}.
    The dashed rectangle indicates the selected
    favorable window, defined by
    $m\in\{2,3,4\}$ and $n_a\leq q^2=169$.
    Within the favorable window, the white star
    marks the configuration with the fewest
    nonzero Pauli strings among those satisfying
    $d_{\mathrm{S}}<0.07$, and the pink diamond
    marks the configuration with the smallest
    Soergel distance.
    The results correspond to a single random
    realization per parameter choice.}
    \label{fig:q13_heatmap}
\end{figure*}

\begin{figure*}
    \centering
    \includegraphics[width=1\linewidth]{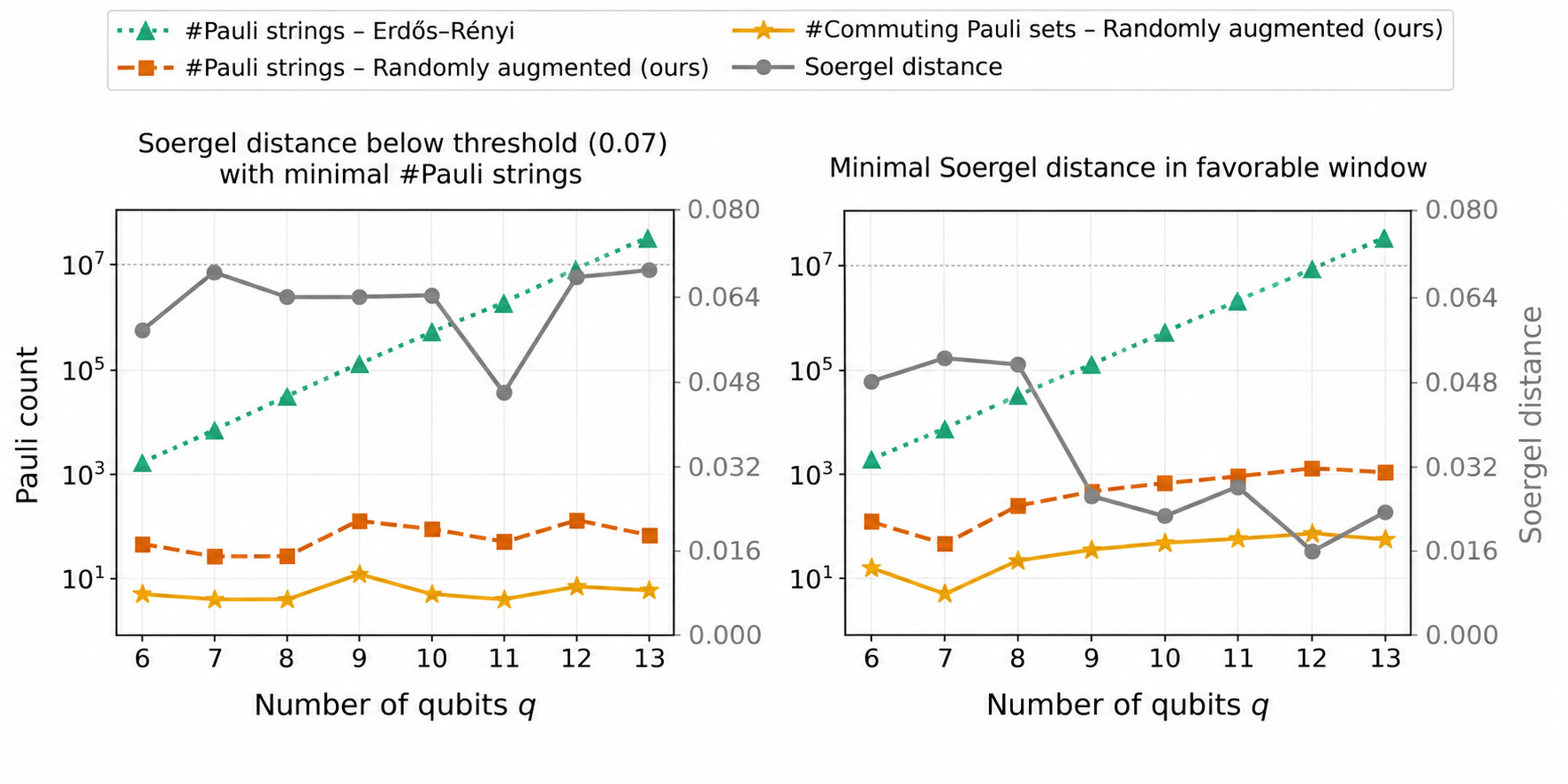}
    \caption{
    Pauli representation cost and spectral agreement of randomly augmented skeleton graph Laplacians compared with weighted ER reference graphs, for $q=6,\ldots,13$ ($N=2^q$) and skeleton degree $d=3$. \textbf{Left}: fewest nonzero Pauli strings subject to $d_{\mathrm{S}}<0.07$ (\protect\whitestar{} in Fig.~\ref{fig:q13_heatmap}). \textbf{Right}: smallest $d_{\mathrm{S}}$ (\textcolor{magenta}{$\blacklozenge$} in Fig.~\ref{fig:q13_heatmap}). All configurations lie within the favorable window ($m\in\{2,3\}$ for $q<9$, $m\in\{2,3,4\}$ for $q\geq 9$, $n_a\leq q^2$). Left axis (logarithmic): number of nonzero Pauli strings of the ER reference (triangles) and of the augmented Laplacian (squares), and number of commuting groups of the augmented Laplacian. Right axis (linear): Soergel distance (circles); the dotted line marks $d_{\mathrm{S}}=0.07$. Each ER reference is matched to its own configuration, so ER counts differ slightly between panels. Results correspond to a single random realization per parameter choice.}
    \label{fig:minimal_threshold}
\end{figure*}

\subsection{Scaling with Graph Size ($q$)}
\label{sec:spectral_evolution_increasing_q}
Having fixed an empirical threshold for spectral agreement,
we next investigate how the spectral properties and Pauli
representation cost of randomly augmented skeleton graphs evolve
with increasing system size. Specifically, we consider
$q=6,\ldots,13$, corresponding to graphs with
$N=2^q$ nodes, and address two complementary questions:
(i) How does the number of Pauli strings required to achieve
a prescribed level of spectral agreement with an ER reference
scale with $q$? 
(ii) What is the smallest spectral discrepancy attainable
within a prescribed polynomial augmentation budget, and
what Pauli representation cost does it require?

To answer both questions, we compute, for each graph size $2^q$, the Soergel distance over a grid of augmentation localities $m$ and numbers of augmentations $n_a$, where the $n_a$ grid is dense up to the polynomial budget $n_a\le q^2$ and is logarithmically spaced beyond it, up to $n_a=2^q$. We then identify the relevant configurations inside the favorable window ($n_a\leq q^2$ and $2\leq m\leq\lceil\log_2 q\rceil$). 
\figref{fig:q13_heatmap} shows the resulting parameter landscape for $q=13$: the Soergel distance between each randomly augmented Laplacian and its weighted ER reference, as a function of $m$ and $n_a$. The dashed rectangle marks 
the favorable window, while the bold tick on the colorbar indicates the threshold $d_{\mathrm{S}}=0.07$, below which configurations satisfy the Soergel-distance criterion. The landscape outside the window is shown to illustrate how larger $m$ or $n_a$ affects spectral agreement beyond the selected resource budget. It is seen that for all localities $m$, small $n_a$ yields large spectral discrepancy. For low locality ($m=2,3$), $d_{\mathrm S}$ decreases rapidly with $n_a$ but saturates at a moderate value, close to the threshold, with little further improvement even for $n_a\gg q^2$. Increasing $m$ lowers the attainable discrepancy, but the number of augmentations needed to reach it grows rapidly. This rapid growth is most apparent in the power-of-two part of the grid ($n_a>q^2$).  

Within the favorable window, we highlight two configurations, addressing questions (i) and (ii), respectively: the white star (\whitestar{}) marks the configuration with the fewest nonzero Pauli strings among those satisfying $d_{\mathrm{S}}<0.07$, i.e., the lowest representation cost at a prescribed similarity threshold. The pink diamond (\textcolor{magenta}{$\blacklozenge$}) marks the configuration with the smallest distance $d_{\mathrm{S}}$ within the window, regardless of Pauli cost. Together, they illustrate the trade-off between spectral similarity to the ER reference and representation cost.
 
\figref{fig:minimal_threshold} summarizes these two configurations for graph sizes $2^q$ with $q = 6, \dots, 13$: the left panel shows the \whitestar{} configurations 
and the right panel shows the \textcolor{magenta}{$\blacklozenge$} configurations. 
For each, we compare the number of nonzero Pauli strings in the augmented Laplacian with that of its weighted ER reference, and report the number of commuting groups in its Pauli decomposition.  
The ER Pauli count grows exponentially with $q$, reaching more than $10^{7}$ at $q=13$. 
In contrast, for the threshold-based configurations (\whitestar{}, left panel), the augmented Laplacians require only $\sim10^{1}$–$10^{2}$ Pauli strings and about ten or fewer commuting groups to reach $d_{\mathrm{S}}<0.07$. For the minimal-distance configurations (\textcolor{magenta}{$\blacklozenge$}, right panel), reducing the distance further to $d_{\mathrm{S}}\approx 0.015$–$0.05$ costs roughly one additional order of magnitude, with up to $\sim10^{3}$ Pauli strings and several tens of commuting groups, still more than four orders of magnitude below the ER reference at $q=13$.

These observations provide numerical evidence that local random augmentations can substantially modify the analytically tractable skeleton spectra and produce Laplacians closely matching the spectra of weighted random-graph references, without sacrificing the compactness of their Pauli representation. In particular, the results support our conjecture that polynomially many augmentations suffice to break the spectral triviality of the underlying skeleton graphs.
We note, however, that these conclusions rest on finite-size numerical experiments and do not establish asymptotic convergence to ER spectra or the computational hardness of spectral tasks. 


\section{Discussion and Outlook}
\label{sec:discussion}

In this work, we developed a scheme for efficiently constructing valid graph Laplacian Hamiltonians representing exponentially large graphs, while maintaining polynomial Pauli decompositions in the number of qubits. We showed that skeleton Laplacians, composed of only $d+1$ Pauli strings, provide a valid but spectrally trivial backbone, and presented numerical evidence that augmenting them with polynomially many random $m$-local Laplacians breaks this triviality: the resulting spectra closely resemble those of density-matched Erd\H{o}s--R\'enyi graphs, while the Pauli representation is orders of magnitude more compact.

Several questions remain open. On the theoretical side, spectral non-triviality is currently supported by finite-size numerical evidence rather than a formal proof; a rigorous analysis, ideally establishing the computational hardness of spectral tasks on these graphs, would place the construction on firmer ground.
Moreover, our construction generates graphs rather than encoding a given one. It would therefore be valuable to understand which graph families admit efficient Pauli representations in general, and whether a given graph can be approximated by tuning the \rop{} hyperparameters ($d$, $S_k$, $m$, $n_a$, and the edge weights) while preserving selected properties, such as its spectrum or connectivity.

On the algorithmic side, 
our construction guarantees, rather than assumes (see \secref{sec:introduction}), efficient and explicit access to the generated graphs, both through polynomial-size Pauli decompositions and as sparse matrices whose nonzero entries can be computed efficiently from the construction parameters, making them suitable for Pauli-based quantum algorithms and for sparse-access Hamiltonian simulation~\cite{berry2007sparse_hamiltonians}. 
A natural next step is therefore to apply quantum spectral algorithms to non-trivial instances of our construction. Phase estimation~\cite{nielsen_chuang2010QC} is the obvious fault-tolerant candidate, while variational eigenvalue solvers~\cite{peruzzo2014vqe} are heuristic candidates for the near-term regime. Of particular interest are quantum Krylov subspace diagonalization algorithms~\cite{epperly2022quantum_subspace_theory,cortes2022krylov_ground_excited}, recently demonstrated on large many-body Hamiltonians on quantum hardware~\cite{yoshioka2025krylov_ibm}. Since the spectral complexity of our Laplacian Hamiltonians is tunable, suitable tuning may allow these algorithms to yield non-trivial results. We note, however, that classical methods may compete for some spectral tasks: since our edge weights are positive, $\mathbf L$ is a stoquastic Hamiltonian (its off-diagonal entries are nonpositive, see \cite{bravyi2006complexity}), and $e^{-t\mathbf L}$ describes a classical random walk on the graph, whose Monte Carlo sampling may be used to estimate the algebraic connectivity $\lambda_2$.

Beyond eigenvalue estimation, our Laplacian Hamiltonians may also serve as testbeds for other quantum algorithmic settings, such as continuous-time quantum walks, whose dynamics are generated directly by the graph Laplacian and for which stoquasticity offers no classical shortcut. Finally, the practical usefulness of our construction will depend on end-to-end costs, including circuit depth, state preparation, and noise, beyond the Pauli count considered here.


\section{Acknowledgments}
\label{sec:acknowledgments}
We thank Gil Cohen from Tel Aviv University for helpful discussions. We thank Reuven Cohen, Shifra Reif, and Uzi Vishne from the Department of Mathematics at Bar-Ilan University for their mathematical insights. Additionally, we thank Daniel Omer and Itamar Goldman for useful notes and comments.


\section{Data and Code Availability}
\label{sec:data_and_code}

The code and experimental data supporting this study
are publicly available in the QSGA
(Quantum Spectral Graph Analysis) GitHub repository
\cite{qsga_github}.

\bibliography{apssamp}

@article{farhi1998quantum,
  title={Quantum computation and decision trees},
  author={Farhi, Edward and Gutmann, Sam},
  journal={Physical Review A},
  volume={58},
  number={2},
  pages={915},
  year={1998},
  publisher={APS}, 
  doi={10.1103/PhysRevA.58.915} 
}

@article{montanaro2016overview,
    title={{Quantum algorithms: an overview}},
    author={Montanaro, Ashley},
    journal={npj Quantum Information},
    volume={2},
    pages={15023},
    year={2016},
    doi={10.1038/npjqi.2015.23}
}

@article{feynman1982physics,
    author = {Feynman, Richard P.},
    title = {{Simulating physics with computers}},
    journal = {International Journal of Theoretical Physics},
    year = {1982},
    volume = {21},
    number = {6},
    pages = {467--488},
    doi = {10.1007/BF02650179},
}

@article{bernstein_vaizrani1997quantum_complexity,
    title = {{Quantum Complexity Theory}},
    author = {Bernstein, Ethan and Vazirani, Umesh},
    journal = {SIAM Journal on Computing},
    volume = {26},
    number = {5},
    pages = {1411--1473},
    year = {1997},
    publisher = {Society for Industrial and Applied Mathematics},
    doi = {10.1137/S0097539796300921}
}

@article{shor1997factoring,
    author = {Shor, Peter W.},
    title = {{Polynomial-Time Algorithms for Prime Factorization and Discrete Logarithms on a Quantum Computer}},
    journal = {SIAM Journal on Computing},
    volume = {26},
    number = {5},
    pages = {1484-1509},
    year = {1997},
    doi = {10.1137/S0097539795293172},
}

@INPROCEEDINGS{dutta2025noise_survey,
    author={Dutta, Abinash and Sarma, Nityananda and Karmakar, Arindam},
    booktitle={2025 IEEE Guwahati Subsection Conference (GCON)}, 
    title={{A Survey of Noise in Quantum Computing}}, 
    year={2025},
    volume={},
    number={},
    pages={1-6},
    doi={10.1109/GCON65540.2025.11173354}
}

@article{roffe2019qec,
    author = {Joschka Roffe},
    title = {{Quantum error correction: an introductory guide}},
    journal = {Contemporary Physics},
    volume = {60},
    number = {3},
    pages = {226--245},
    year = {2019},
    publisher = {Taylor \& Francis},
    doi = {10.1080/00107514.2019.1667078},
}

@article{deabreu2006algberaic_connectivity,
  title = {{Old and new results on algebraic connectivity of graphs}},
  journal = {Linear Algebra and its Applications},
  volume = {423},
  number = {1},
  pages = {53-73},
  year = {2007},
  note = {Special Issue devoted to papers presented at the Aveiro Workshop on Graph Spectra},
  issn = {0024-3795},
  doi = {10.1016/j.laa.2006.08.017},
  author = {Nair Maria Maia {de Abreu}},
}

@article{aaronson2005guest,
  title={Guest column: {NP}-complete problems and physical reality},
  author={Aaronson, Scott},
  journal={ACM Sigact News},
  volume={36},
  number={1},
  pages={30--52},
  year={2005},
  publisher={ACM, New York, NY, USA}
}

@article{shor2003more_quantum_algorithms,
  author = {Shor, Peter W.},
  title = {{Why haven't more quantum algorithms been found?}},
  year = {2003},
  issue_date = {January 2003},
  publisher = {Association for Computing Machinery},
  address = {New York, NY, USA},
  volume = {50},
  number = {1},
  issn = {0004-5411},
  doi = {10.1145/602382.602408},
  journal = {J. ACM},
  month = jan,
  pages = {87–90},
  numpages = {4}
}

@book{nielsen_chuang2010QC,
  title     = {{Quantum Computation and Quantum Information: 10th Anniversary Edition}},
  author    = {Nielsen, Michael A. and Chuang, Isaac L.},
  year      = {2010},
  publisher = {Cambridge University Press},
  address   = {Cambridge, UK},
  doi       = {10.1017/CBO9780511976667}
}

@book{godsil2001AGT,
  author    = {Chris Godsil and Gordon Royle},
  title     = {{Algebraic Graph Theory}},
  series    = {Graduate Texts in Mathematics},
  volume    = {207},
  publisher = {Springer},
  address   = {New York},
  year      = {2001},
  isbn      = {978-1-4613-0163-9},
  doi       = {10.1007/978-1-4613-0163-9}
}

@book{chung1997SGT,
  title = {{Spectral Graph Theory}},
  author = {Chung, Fan R. K.},
  year = {1997},
  publisher = {American Mathematical Society},
  address = {Providence, RI},
  series = {CBMS Regional Conference Series in Mathematics},
  number = {92},
  doi = {10.1090/cbms/092}
}

@techreport{whitcomb2020kronecker_notes,
  title        = {{Notes on Kronecker Products}},
  author       = {Whitcomb, Louis L.},
  institution  = {Department of Mechanical Engineering, Johns Hopkins University},
  year         = {2020},
  note         = {Lecture notes},
  url          = {https://dscl.lcsr.jhu.edu/wp-content/uploads/2020/03/Notes_on_Kronecker_Products.pdf},
  urldate      = {2025-10-30}
}

@article{lovasz1975graph_spectra,
  author  = {Lov{\'a}sz, L{\'a}szl{\'o}},
  title   = {{Spectra of graphs with transitive groups}},
  journal = {Periodica Mathematica Hungarica},
  volume  = {6},
  number  = {2},
  pages   = {191--195},
  year    = {1975},
  doi     = {10.1007/BF02018821}
}

@article{bbbv1997strengths_qc,
  author = {Bennett, Charles H. and Bernstein, Ethan and Brassard, Gilles and Vazirani, Umesh},
  title = {{Strengths and Weaknesses of Quantum Computing}},
  journal = {SIAM Journal on Computing},
  volume = {26},
  number = {5},
  pages = {1510-1523},
  year = {1997},
  doi = {10.1137/S0097539796300933},
}

@article{babbush2025grandchallengequantumapplications,
  title={Grand challenge of quantum applications},
  author={Babbush, Ryan and King, Robbie and Boixo, Sergio and Huggins, William and Khattar, Tanuj and Low, Guang Hao and McClean, Jarrod R and O’Brien, Thomas and Rubin, Nicholas C},
  journal={PRX Quantum},
  volume={7},
  number={2},
  pages={020101},
  year={2026},
  publisher={APS},
  doi={10.1103/6r9l-lynr}
}

@article{eisert2025mindgapsfraughtroad,
  title={Mind the gaps: The fraught road to quantum advantage},
  author={Eisert, Jens and Preskill, John},
  journal={arXiv preprint arXiv:2510.19928},
  year={2025},
  doi={10.48550/arXiv.2510.19928}
}

@incollection{mohar1991laplacian,
  author    = {Bojan Mohar},
  title     = {{The Laplacian Spectrum of Graphs}},
  booktitle = {Graph Theory, Combinatorics, and Applications},
  volume    = {2},
  pages     = {871--898},
  year      = {1991},
  publisher = {Wiley},
  url       = {https://www.academia.edu/download/95545088/BM91_GTCA2_Mohar_LaplacianSpectrum.pdf}
}

@article{lloyd1996universal,
  author = {Seth Lloyd },
  title = {{Universal Quantum Simulators}},
  journal = {Science},
  volume = {273},
  number = {5278},
  pages = {1073-1078},
  year = {1996},
  doi = {10.1126/science.273.5278.1073}
}

@article{childs2018simulation,
  author = {Andrew M. Childs  and Dmitri Maslov  and Yunseong Nam  and Neil J. Ross  and Yuan Su },
  title = {{Toward the first quantum simulation with quantum speedup}},
  journal = {Proceedings of the National Academy of Sciences},
  volume = {115},
  number = {38},
  pages = {9456-9461},
  year = {2018},
  doi = {10.1073/pnas.1801723115}
}

@article{yoshioka2024condensed_matter_crossover,
  author    = {Nobuyuki Yoshioka and Tsuyoshi Okubo and Yasunari Suzuki and Yuki Koizumi and Wataru Mizukami},
  title     = {{Hunting for quantum-classical crossover in condensed matter problems}},
  journal   = {npj Quantum Information},
  year      = {2024},
  volume    = {10},
  number    = {1},
  pages     = {45},
  doi       = {10.1038/s41534-024-00839-4},
  issn      = {2056-6387}
}

@article{marthaler2025good_use_case_quantum,
  title={What is a good use case for quantum computers?},
  author={Marthaler, Michael and Pinski, Peter and Rybkin, Vladimir and Schwenk, Iris and Stadler, Pascal and Walt, Marina},
  journal={arXiv preprint arXiv:2506.15426},
  year={2025},
  doi={10.48550/arXiv.2506.15426}
}

@article{guzik2005molecular,
	author = {Alán Aspuru-Guzik  and Anthony D. Dutoi  and Peter J. Love  and Martin Head-Gordon },
	title = {{Simulated Quantum Computation of Molecular Energies}},
	journal = {Science},
	volume = {309},
	number = {5741},
	pages = {1704-1707},
	year = {2005},
	doi = {10.1126/science.1113479}
}

@article{riken2014quantum_simulation,
  title = {{Quantum simulation}},
  author = {Georgescu, I. M. and Ashhab, S. and Nori, Franco},
  journal = {Rev. Mod. Phys.},
  volume = {86},
  issue = {1},
  pages = {153--185},
  numpages = {33},
  year = {2014},
  month = {Mar},
  publisher = {American Physical Society},
  doi = {10.1103/RevModPhys.86.153}
}

@article{berry2007sparse_hamiltonians,
  author  = {Berry, Dominic W. and Ahokas, Graeme and Cleve, Richard and Sanders, Barry C.},
  title   = {{Efficient Quantum Algorithms for Simulating Sparse Hamiltonians}},
  journal = {Communications in Mathematical Physics},
  year    = {2007},
  volume  = {270},
  number  = {2},
  pages   = {359--371},
  doi     = {10.1007/s00220-006-0150-x}
}

@article{fiedler1973algebraic_connectivity,
  author = {Fiedler, Miroslav},
  title = {{Algebraic connectivity of graphs}},
  journal = {Czechoslovak Mathematical Journal},
  volume = {23},
  number = {2},
  pages = {298--305},
  year = {1973},
  doi = {10.21136/CMJ.1973.101168}
}

@article{granet2025superconducting,
  title={Superconducting pairing correlations on a trapped-ion quantum computer},
  author={Granet, Etienne and Lin, Sheng-Hsuan and H{\'e}mery, Kevin and Haghshenas, Reza and Andres-Martinez, Pablo and Stephen, David T and Ransford, Anthony and Arkinstall, Jake and Allman, MS and Campora, Pete and others},
  journal={arXiv preprint arXiv:2511.02125},
  year={2025},
  doi={10.48550/arXiv.2511.02125}
}

@article{farhi2014qaoa,
  title={A quantum approximate optimization algorithm},
  author={Farhi, Edward and Goldstone, Jeffrey and Gutmann, Sam},
  journal={arXiv preprint arXiv:1411.4028},
  year={2014},
  doi={10.48550/arXiv.1411.4028}
}

@inproceedings{childs2003exponential,
    author = {Childs, Andrew M. and Cleve, Richard and Deotto, Enrico and Farhi, Edward and Gutmann, Sam and Spielman, Daniel A.},
    title = {{Exponential algorithmic speedup by a quantum walk}},
    year = {2003},
    isbn = {1581136749},
    publisher = {Association for Computing Machinery},
    address = {New York, NY, USA},
    doi = {10.1145/780542.780552},
    booktitle = {Proceedings of the Thirty-Fifth Annual ACM Symposium on Theory of Computing},
    pages = {59–68},
    numpages = {10},
    location = {San Diego, CA, USA},
    series = {STOC '03}
}

@article{kerenidis2021quantum_spectral_clustering,
  title = {{Quantum spectral clustering}},
  author = {Kerenidis, Iordanis and Landman, Jonas},
  journal = {Phys. Rev. A},
  volume = {103},
  issue = {4},
  pages = {042415},
  numpages = {11},
  year = {2021},
  month = {Apr},
  publisher = {American Physical Society},
  doi = {10.1103/PhysRevA.103.042415}
}

@article{de_wolf2022sparsification,
	author = {Apers, Simon and de Wolf, Ronald},
	title = {{Quantum Speedup for Graph Sparsification, Cut Approximation, and Laplacian Solving}},
	journal = {SIAM Journal on Computing},
	volume = {51},
	number = {6},
	pages = {1703-1742},
	year = {2022},
	doi = {10.1137/21M1391018},
}

@article{rancic2023maxcut,
  title = {{Noisy intermediate-scale quantum computing algorithm for solving an $n$-vertex MaxCut problem with log($n$) qubits}},
  author = {Ran\ifmmode \check{c}\else \v{c}\fi{}i\ifmmode \acute{c}\else \'{c}\fi{}, Marko J.},
  journal = {Phys. Rev. Res.},
  volume = {5},
  issue = {1},
  pages = {L012021},
  numpages = {6},
  year = {2023},
  month = {Feb},
  publisher = {American Physical Society},
  doi = {10.1103/PhysRevResearch.5.L012021}
}

@article{angelakis2021qubit_efficient,
  doi = {10.22331/q-2021-05-04-454},
  title = {{Qubit-efficient encoding schemes for binary optimisation problems}},
  author = {Tan, Benjamin and Lemonde, Marc-Antoine and Thanasilp, Supanut and Tangpanitanon, Jirawat and Angelakis, Dimitris G.},
  journal = {{Quantum}},
  issn = {2521-327X},
  publisher = {{Verein zur F{\"{o}}rderung des Open Access Publizierens in den Quantenwissenschaften}},
  volume = {5},
  pages = {454},
  month = may,
  year = {2021}
}

@article{qemc2026,
  author  = {Yovav Tene-Cohen and Tomer Kelman and Ohad Lev and Adi Makmal},
  title   = {{A Variational Qubit-Efficient MaxCut Heuristic Algorithm}},
  journal = {npj Quantum Information},
  year    = {2026},
  volume  = {12},
  number  = {1},
  pages   = {50},
  doi     = {10.1038/s41534-026-01186-2}
}

@article{erdos_renyi1960graphs,
  author  = {Erdős, Paul and Rényi, Alfréd},
  title   = {{On the Evolution of Random Graphs}},
  journal = {Publication of the Mathematical Institute of the Hungarian Academy of Sciences},
  volume  = {5},
  pages   = {17--61},
  year    = {1960}
}

@article{oghlan2007gnp_laplacian_eigenvalues,
    title={{On the Laplacian Eigenvalues of Gn,p}},
    volume={16},
    DOI={10.1017/S0963548307008693},
    number={6},
    journal={Combinatorics, Probability and Computing},
    author={Coja-Oghlan, Amin},
    year={2007},
    pages={923–946}
}

@article{ding2010spectral,
  author = {Ding, Xue and Jiang, Tiefeng},
  title = {{Spectral distributions of adjacency and Laplacian matrices of random graphs}},
  journal = {The Annals of Applied Probability},
  volume = {20},
  number = {6},
  pages = {2086--2117},
  year = {2010},
  doi = {10.1214/10-AAP677}
}

@article{levy2025similarity_measures,
  author    = {Levy, Avivit and Shalom, B. Riva and Chalamish, Michal},
  title     = {{A guide to similarity measures and their data science applications}},
  journal   = {Journal of Big Data},
  year      = {2025},
  volume    = {12},
  number    = {1},
  pages     = {188},
  doi       = {10.1186/s40537-025-01227-1}
}

@article{peruzzo2014vqe,
  title     = {{A variational eigenvalue solver on a photonic quantum processor}},
  author    = {Peruzzo, Alberto and McClean, Jarrod and Shadbolt, Peter and Yung, Man-Hong and Zhou, Xiao-Qi and Love, Peter J. and Aspuru-Guzik, Al\'an and O'Brien, Jeremy L.},
  journal   = {Nature Communications},
  volume    = {5},
  number    = {1},
  pages     = {4213},
  year      = {2014},
  publisher = {Nature Publishing Group},
  doi       = {10.1038/ncomms5213}
}

@article{yoshioka2025krylov_ibm,
  author = {Yoshioka, Nobuyuki and Amico, Mirko and Kirby, William and Jurcevic, Petar and Dutt, Arkopal and Fuller, Bryce and Garion, Shelly and Haas, Holger and Hamamura, Ikko and Ivrii, Alexander and Majumdar, Ritajit and Minev, Zlatko and Motta, Mario and Pokharel, Bibek and Rivero, Pedro and Sharma, Kunal and Wood, Christopher J. and Javadi-Abhari, Ali and Mezzacapo, Antonio},
  title = {{Krylov diagonalization of large many-body Hamiltonians on a quantum processor}},
  journal = {Nature Communications},
  year = {2025},
  volume = {16},
  number = {1},
  pages = {5014},
  doi = {10.1038/s41467-025-59716-z}
}

@article{epperly2022quantum_subspace_theory,
  author = {Epperly, Ethan N. and Lin, Lin and Nakatsukasa, Yuji},
  title = {{A Theory of Quantum Subspace Diagonalization}},
  journal = {SIAM Journal on Matrix Analysis and Applications},
  volume = {43},
  number = {3},
  pages = {1263-1290},
  year = {2022},
  doi = {10.1137/21M145954X}
}

@article{cortes2022krylov_ground_excited,
  title = {{Quantum Krylov subspace algorithms for ground- and excited-state energy estimation}},
  author = {Cortes, Cristian L. and Gray, Stephen K.},
  journal = {Phys. Rev. A},
  volume = {105},
  issue = {2},
  pages = {022417},
  numpages = {15},
  year = {2022},
  month = {Feb},
  publisher = {American Physical Society},
  doi = {10.1103/PhysRevA.105.022417},
}

@article{cerezo_et_al2021vqas,
  author  = {Cerezo, M. and Arrasmith, Andrew and Babbush, Ryan and Benjamin, Simon C. and Endo, Suguru and Fujii, Keisuke and McClean, Jarrod R. and Mitarai, Kosuke and Yuan, Xiao and Cincio, Lukasz and Coles, Patrick J.},
  title   = {{Variational Quantum Algorithms}},
  journal = {Nature Reviews Physics},
  year    = {2021},
  volume  = {3},
  number  = {9},
  pages   = {625--644},
  doi     = {10.1038/s42254-021-00348-9}
}

@article{aolita2025optimization_few_qubits,
  author  = {Sciorilli, Marco and Borges, Lucas and Patti, Taylor L. and García-Martín, Diego and Camilo, Giancarlo and Anandkumar, Anima and Aolita, Leandro},
  title   = {{Towards large-scale quantum optimization solvers with few qubits}},
  journal = {Nature Communications},
  year    = {2025},
  volume  = {16},
  pages   = {476},
  doi     = {10.1038/s41467-024-55346-z}
}

@article{bravyi2006complexity,
  title={The complexity of stoquastic local Hamiltonian problems},
  author={Bravyi, Sergey and Divincenzo, David P and Oliveira, Roberto I and Terhal, Barbara M},
  journal={arXiv preprint quant-ph/0606140},
  year={2006}
}

@article{yoffe2025qubit,
  title={A qubit-efficient variational selected configuration-interaction method},
  author={Yoffe, Daniel and Entin, Noga and Natan, Amir and Makmal, Adi},
  journal={Quantum Science and Technology},
  volume={10},
  number={1},
  pages={015020},
  year={2025},
  publisher={IOP Publishing}
}

@misc{qsga_github,
    title = {{QSGA: Quantum Spectral Graph Analysis}},
    howpublished = {\url{https://github.com/ohadlev77/qsga}}
}

\end{document}